\documentclass[a4paper,reqno]{amsart}
\usepackage{graphicx}%
\usepackage{multirow}%
\usepackage{amsmath,amssymb,amsfonts}%
\usepackage{amsthm}%
\usepackage[title]{appendix}%
\usepackage{xcolor}%
\usepackage{textcomp}%
\usepackage{manyfoot}%
\usepackage{booktabs}%
\usepackage{array}%
\usepackage{listings}%
\usepackage{enumerate}%
\usepackage{verbatim}%
\usepackage{latexsym}%
\usepackage{lineno}
\usepackage[colorlinks,linkcolor=blue,anchorcolor=blue,citecolor=blue,urlcolor=blue]{hyperref}
\def\F{\mathbb{F}}
\def\Tr{\operatorname{Tr}}
\def\wt{\operatorname{wt}}
\def\Supp{\operatorname{Supp}}
\def\rad{\operatorname{rad}}

\newtheorem{theorem}{Theorem}[section]
\newtheorem{lemma}[theorem]{Lemma}
\newtheorem{example}[theorem]{Example}
\newtheorem{corollary}[theorem]{Corollary}
\newtheorem{proposition}[theorem]{Proposition}
\newtheorem{definition}[theorem]{Definition}
\newtheorem{remark}[theorem]{Remark}
\numberwithin{equation}{section}
{\centering
\title[Weight hierarchies of descended quadratic-form codes]{Complete generalized Hamming weight hierarchies of descended quadratic-form codes}
}
\author{Xiumei Li}
\address{School of Mathematical Sciences, Qufu Normal University, Qufu, 273165, China}
\email{lxiumei2013@qfnu.edu.cn}
\date{\today}
\begin{document}
\begin{abstract}
Let $q=p^e$ and $Q:\F_{q^m}\to\F_q$ be a quadratic form of positive rank. We determine the complete generalized Hamming weight hierarchies of both families of descended $\F_p$-linear codes of Xie, Ouyang and Mao for every admissible descent index. The formulas depend only on the dimension, rank and Witt type of $Q$ and hold in both characteristics, including forms nonzero on the polar radical in characteristic two. For nonsplit even rank and odd rank, the parent minimum-distance bound is not sharp at intermediate dimensions not divisible by $e$. Multiplicity counts in trace annihilators, singular-subspace avoidance, Chevalley--Warning and a multiplicity-preserving extension to even rank give sharp bounds with explicit extremizers. Outside the binary rank-one exception, both codes have a common four-branch hierarchy up to their shared dimension. A perturbed-quadratic fibre extremum supplies the parent hierarchies, recovering known graph-code and binary results.
\end{abstract}
\maketitle

\section{Introduction}\label{sec:intro}

For an $[n,k]_q$ linear code $\mathcal C$, its $r$-th generalized Hamming
weight is $d_r(\mathcal C)=\min_{K\in[\mathcal C,r]_q}|\Supp(K)|$,
where $[\mathcal C,r]_q$ is the set of its $r$-dimensional subcodes and
$\Supp(K)=\{i:c_i\ne0\text{ for some }c\in K\}$. These weights
\cite{HKM1977,W1991} are central to the wire-tap channel, trellis
complexity and the geometry of codes; see \cite{F1994,TV1995,TVN2007}.
Classical examples include quadric codes \cite{W1994,WW1997}
and Reed--Muller codes \cite{HP1998}. For additive and matrix-product
codes see also \cite{DK2025,S2025}.

Quadratic forms yield many few-weight linear codes
\cite{CDY2005,DLLZ2016,DMT2019,FL2007,LLQ2009,TXF2017,YYZ2017,YCD2006,ZHJYC2010,ZWHZ2014}.
In particular, Xie, Ouyang and Mao \cite{XOM2023} introduced the
$\F_q$-linear codes, for $X=\F_{q^m}$ and $Q:X\to\F_q$ quadratic,
\[
\begin{aligned}
\mathcal C_Q&=\{(aQ(x)-\Tr_{q^m/q}(bx))_{x\in X^*}:a\in\F_q,\ b\in X\},\\
\mathcal C'_Q&=\{(aQ(x)-\Tr_{q^m/q}(bx)+c)_{x\in X}:a,c\in\F_q,\ b\in X\}.
\end{aligned}
\]
They determined the weight distributions and introduced trace descent
to $\F_p$ \cite[Theorems 4, 5 and Section 4.1]{XOM2023}. We determine
the complete hierarchies of $\mathcal C_{Q,N}$ and $\mathcal C'_{Q,N}$.

\emph{Relation to known parent-code results.}
The defining set of Hu, Li and Li \cite[Theorem 3.8]{HLL2025},
$\{(x,y)\ne(0,0):f(x)+\Tr_{p^{s_2}/p}(\alpha y)=0\}$, specializes for
$s_1=m$, $s_2=1$, $\alpha=1$, $f=Q$ to the graph
$\{(x,-Q(x)):x\ne0\}$. Its evaluation at $(x,-Q(x))$ is
$\Tr_{q^m/q}(ux)-vQ(x)$, exactly our word with $(a,b)=(-v,-u)$.
Thus their hierarchy for odd prime $q$ and rank at least three is
already the hierarchy of $\mathcal C_Q$. The same specialization of
\cite[Theorem 4.8]{LCL2026} covers arbitrary odd $q$ in that rank
range. A nonzero level $\beta$ in \cite[Theorem 4.9]{LCL2026} gives
the subcode with $c=-a\beta$, not the full $\mathcal C'_Q$;
however, translation and shortening recover the shared parent-code
levels (Lemma~\ref{lem:redprime}). For $q=2$ and positive polar rank
the result for $\mathcal C'_Q$ is also known
\cite[Theorem 26]{CLWZ2026}. We use the parent-code results as tools,
giving a direct uniform derivation valid also for lower ranks and
extension fields of characteristic two.

The common-zero method \cite{JFW2017,LWWZ2025,DZ2026} leads to
the extremum $M(s)$ in Theorem~\ref{thm:Ms}, extending the fixed-level
quadric viewpoint \cite{L2021,LL2022,LZW2023,W1994,WW1997} by maximizing
over linear perturbations and levels. The perturbation does not change
the maximum in odd characteristic but may increase it in characteristic
two because of the polar radical. We use classical quadratic character
sums \cite{K1993,K1997}; Theorem~\ref{thm:Ms} and Lemma~\ref{lem:red}
recover the overlapping odd-characteristic graph hierarchies.

\emph{The descent problem and main result.}
For $N=1$, a descended word has coordinates indexed by
$(x,\lambda)$, $\lambda\in\F_q^*$, with value
$\Tr_{q/p}(\lambda g_v(x))$, where $g_v$ is the parent evaluation
function. The repetition equivalence of Li, Sha and Sun
\cite[Theorem 4.2 of the revised manuscript]{LSS} reduces every admissible $N$ to this case.
When $e=1$, descent gives repetitions of the parent codes.
The earlier preprint of this work (\href{https://arxiv.org/abs/2612.41638}{arXiv:2612.41638}) left the general descent extremum without a closed formula. For $e>1$, however, $\F_p$-linear message spaces need not be
$\F_q$-linear. The relevant annihilator intersection is with a
multiset of representing vectors, not an ordinary $\F_q$-quadric
section. In particular, the primed columns are precisely
$(u,y,z)$ satisfying $Q(y)=uz$, $z\ne0$, whereas the unprimed
columns have nonconstant multiplicities.

Theorem~\ref{thm:desc} gives a complete closed hierarchy, including
the intermediate levels $r=r_*+i$, $0<i<e$, where
$r_*=e(m-e_0)$ and $e_0$ is the maximal totally singular dimension.
The equality $Nd_{ej}=(q-1)d_j$ alone does not determine these levels.
For $N=1$, in nonsplit even rank and odd rank the exact weight at
$r=r_*+i$ exceeds the lower bound obtained from the two parent
weight classes by $\delta_Q(1-p^{-i})$. Matching constructions and sharp bounds use singular-subspace avoidance
(Lemma~\ref{lem:disjoint-singular}), a coset zero count
(Lemma~\ref{lem:coset-zeros}) and multiplicity-preserving augmentation
for odd rank. The contribution is the intermediate extremum and hence
the full prime-field hierarchy, rather than the descent map or known
parent-code formulas.

The bivariate codes of Li, Sha and Sun \cite{LSS} are evaluated on
independent variables. When the extension degrees coincide,
restriction to the diagonal gives our codes (also retaining the
whole descent block in the descended case). Their hierarchies do
not determine the diagonal puncturing: for $q=3$, $m=3$, the forms
$x_1^2$ and $x_1x_2+x_3^2$ have the same bivariate hierarchy
$(486,648,702,720)$ by \cite[Theorem 3.6]{LSS}, but different
univariate hierarchies $(9,18,24,26)$ and $(15,21,24,26)$.
In the bivariate case, summation over the independent linear
variable eliminates the nonzero linear coefficients; it cannot
do so here. Accordingly the bivariate coefficient-space extrema
\cite[Theorems 4.4 and 4.8]{LSS} do not provide the
annihilator extremum required for our intermediate levels.

Sections~\ref{sec:pre}--\ref{sec:ghw} develop the parent-code
theory; Section~\ref{sec:desc} gives the main result and examples.

\section{Preliminaries}\label{sec:pre}

\subsection{Notations and conventions}\label{subsec:not}

Throughout, $q=p^{e}$ with $e\ge1$ and $\F_{q^{m}}$ is
regarded as an $m$-dimensional vector space over $\F_{q}$. The trace pairing
$(b,x)\mapsto\Tr_{q^{m}/q}(bx)$ is nondegenerate and is used to identify
$\F_{q^{m}}$ with its dual. Unless indicated otherwise, dimensions in Sections~\ref{sec:pre}
and~\ref{sec:ghw} are over $\F_q$. For an $\F_q$-bilinear pairing $B$ write
$B_p=\Tr_{q/p}\circ B$. If $B$ is nondegenerate, then so is $B_p$: for a
nonzero vector $v$, the nonzero $\F_q$-linear functional $B(v,\cdot)$ is onto,
and $\Tr_{q/p}$ is a nonzero functional by trace duality.
For an $\F_p$-subspace $H$ of an $n$-dimensional $\F_q$-space with a symmetric
nondegenerate pairing, its $B_p$-annihilator has $\F_p$-dimension
$en-\dim_{\F_p}H$ and taking the annihilator twice recovers $H$.
If $H$ is $\F_q$-linear, its $B$- and $B_p$-annihilators coincide:
$B(v,h)=0$ follows from $\Tr_{q/p}(\lambda B(v,h))=0$ for all
$\lambda\in\F_q$. This coincidence need not hold for merely $\F_p$-linear $H$.
We write $\F_{q^{m}}^{\ast}=\F_{q^{m}}\setminus\{0\}$.
For odd $p$, let $\eta$ be the quadratic character of $\F_{q}^{\ast}$ extended by $\eta(0)=0$. Let
$\zeta_{p}=\mathrm{e}^{2\pi \mathrm{i}/p}$; the canonical additive character is
$z\mapsto\zeta_{p}^{\Tr_{q/p}(z)}$, the convention of \cite{HLL2025,LCL2026}.
As in \cite{LCL2026} we put $\upsilon(0)=q-1$ and $\upsilon(z)=-1$ for
$z\in\F_{q}^{\ast}$.

The following reduction is standard; it is the point of departure of the method of
\cite{HLL2025,LCL2026} and is used in the same form in \cite{LSS}.

\begin{lemma}\cite[Lemma 2.2]{LSS}\label{lem:ghw}
Let $\mathcal{C}\subseteq\F_{q}^{n}$ be an $[n,k]_{q}$ code and let
$\phi:P\to\mathcal{C}$ be an $\F_{q}$-linear isomorphism from a $k$-dimensional
$\F_{q}$-space $P$ of messages. Write $\phi(v)_{x}=f_{x}(v)$ for the coordinate indexed
by $x$. For an $r$-dimensional subspace $H\le P$ put
\begin{linenomath}\begin{equation}\label{eq:NHz}
N(H)=\#\{\,x:\ f_{x}(v)=0\ \text{for all }v\in H\,\}.
\end{equation}\end{linenomath}
Then
\[
d_{r}(\mathcal{C})=n-\max_{\substack{H\le P\\ \dim H=r}}N(H),\qquad 1\le r\le k.
\]
\end{lemma}


\subsection{Quadratic forms over finite fields}\label{subsec:quad}

The general references for this subsection are \cite{EKM2008,Hou2018,LN1997,Wan2003}.

Let $Q:\F_{q^{m}}\to\F_{q}$ be a quadratic
form, i.e.\ $Q(\lambda x)=\lambda^{2}Q(x)$ for $\lambda\in\F_{q}$ and
\begin{linenomath}\begin{equation}\label{eq:pol}
F(x,y)=Q(x+y)-Q(x)-Q(y)
\end{equation}\end{linenomath}
is $\F_{q}$-bilinear; in characteristic two the minus sign may be read as a plus. For a subspace $W$, write $F|_W$ for $F|_{W\times W}$. 
Two quadratic forms $Q:V\to\F_{q}$ and $Q':W\to\F_{q}$ on finite-dimensional
$\F_{q}$-spaces are called \emph{equivalent} if there is an $\F_{q}$-linear
isomorphism $\tau:V\to W$ with $Q(v)=Q'(\tau(v))$ for all $v\in V$; such forms are
also called \emph{isometric}, and we speak of the \emph{isometry type} of $(V,Q)$.
Choose a basis $\{\alpha_{1},\dots,\alpha_{m}\}$ of $\F_{q^{m}}$. For $v\in\F_{q^{m}}$
let $X=(X_{1},\dots,X_{m})^{\mathrm{T}}$ be its column coordinate vector under this basis. Then $Q$
is equivalent to the quadratic form
$Q':\F_{q}^{m}\to\F_{q}$, $Q'(X)=Q(v)$.
Relative to this basis $Q'$ and its polar form $F'(X,Y)=Q'(X+Y)-Q'(X)-Q'(Y)$ are given as
follows, according to the parity of $p$.
If $p$ is odd, put $a_{ij}=\frac12F(\alpha_{i},\alpha_{j})$; then
$A=(a_{ij})_{m\times m}$ is symmetric and
\[
Q'(X)=X^{\mathrm{T}}AX=\sum_{1\le i,j\le m}a_{ij}X_{i}X_{j},\qquad F'(X,Y)=2X^{\mathrm{T}}AY.
\]
If $p=2$, then $F$ is alternating and
\[
Q'(X)=X^{\mathrm{T}}M_{Q}X=\sum_{1\le i\le m}Q(\alpha_{i})X_{i}^{2}
+\sum_{1\le i<j\le m}F(\alpha_{i},\alpha_{j})X_{i}X_{j},
\]
\[
F'(X,Y)=\sum_{1\le i<j\le m}F(\alpha_{i},\alpha_{j})(X_{i}Y_{j}+X_{j}Y_{i}),
\]
where $M_{Q}$ is the upper triangular matrix with diagonal entries $Q(\alpha_{i})$
and $(i,j)$-entries $F(\alpha_{i},\alpha_{j})$ for $i<j$ \cite[eq.~(3)]{LZW2023}.
In column coordinates, equivalent forms are related by a nonsingular linear
substitution $Q_2(X)=Q_1(MX)$ with $M$ an invertible $m\times m$ matrix over
$\F_{q}$, the column-vector version of \cite[Section 2.3]{XOM2023}. We write $0^{k}$ for the zero form on a
$k$-dimensional space and $Q_{1}\oplus Q_{2}$ for the \emph{orthogonal direct sum}
on $V_{1}\oplus V_{2}$, given by
$(Q_{1}\oplus Q_{2})(v_{1}+v_{2})=Q_{1}(v_{1})+Q_{2}(v_{2})$; its polar form
vanishes between the two summands. 
These coordinates and, in characteristic two, the matrix $M_{Q}$ are used in
Proposition~\ref{prop:std} and \eqref{eq:rank2}.

For a
subspace $X\le \F_{q^{m}}$ let $X^{\perp_{Q}}=\{\,x\in \F_{q^{m}}:\ F(x,y)=0\ \text{for all }y\in X\,\}$
be its polar orthogonal complement under $Q$ in the sense of \cite{L2021,LL2022}. Put
\begin{linenomath}\begin{equation}\label{eq:rad}
\begin{gathered}
\rad(Q)=\F_{q^{m}}^{\perp_{Q}}=\{\,x\in \F_{q^{m}}:\ F(x,y)=0\ \text{for all }y\in \F_{q^{m}}\,\},\\
\nu:=\dim\rad(Q),\qquad
\ker Q=\{\,x\in\rad(Q):\ Q(x)=0\,\},\\
r_{Q}:=m-\dim\ker Q,\qquad \sigma:=\nu-\dim\ker Q .
\end{gathered}
\end{equation}\end{linenomath}
Thus $m-\nu=r_{Q}-\sigma$ is the rank of the polar form $F$, while $r_{Q}$ is the
rank of the quadratic form $Q$ \cite[(6.53)]{Hou2018}, \cite[(4)]{LZW2023}; in the
notation of \cite{HLL2025,LCL2026} the radical is $\F_{q^{m}}^{\perp_{Q}}$. We call $\sigma$ the
\emph{type} of $Q$; by the next lemma it is $0$ or $1$.
Here $\ker Q$ means the singular radical, not the full zero set of $Q$.
For any $\F_q$-subspace $S$, passing to the nondegenerate polar quotient
by $\rad(Q)$ gives
\[
\dim S^{\perp_Q}=m-\dim S+\dim(S\cap\rad(Q)),\qquad
(S^{\perp_Q})^{\perp_Q}=S+\rad(Q).
\]
Indeed, the image of $S$ in the quotient has dimension
$\dim S-\dim(S\cap\rad(Q))$ and its orthogonal complement there has
the complementary dimension; taking inverse images proves both identities.
The usual complementary-dimension formula without the radical term
is valid for the nondegenerate trace pairing, not in general for $F$.

\begin{lemma}[the radical]\label{lem:rad}
The restriction $Q|_{\rad(Q)}$ is additive. Separating the two characteristics:
\begin{enumerate}[(i)]
\item If $p$ is odd, then $Q|_{\rad(Q)}\equiv0$, so $\ker Q=\rad(Q)$,
$\dim\ker Q=\nu$ and $\sigma=0$.
\item If $p=2$, then the image of $Q|_{\rad(Q)}$ is an $\F_{q}$-subspace of $\F_{q}$;
hence either $Q|_{\rad(Q)}\equiv0$, or $Q|_{\rad(Q)}$ maps onto $\F_{q}$. Moreover
$\ell_{Q}(r):=Q(r)^{2^{e-1}}$ is an $\F_{q}$-linear functional
on $\rad(Q)$ with $\ker\ell_{Q}=\ker Q$; consequently $\sigma\in\{0,1\}$ and
$\dim\ker Q=\nu-\sigma$, with $\sigma=1$ exactly when $\ell_{Q}\not\equiv0$.
\end{enumerate}
\end{lemma}

\begin{proof}
On any totally isotropic subspace (i.e., one on which $F$ vanishes),
$Q$ is additive and $Q(\lambda x)=\lambda^2Q(x)$.
For odd $p$, $2Q(x)=F(x,x)$ gives $Q|_{\rad(Q)}=0$.
For $p=2$, inverse squaring on $\F_q$ shows that
$\ell_Q(x)=Q(x)^{2^{e-1}}$ is $\F_q$-linear on every such subspace,
in particular on $\rad(Q)$. Thus its restriction there is zero or
surjective, with kernel $\ker Q$. Rank--nullity proves (ii), including
the assertions about $\sigma$ and the image of $Q$.
\end{proof}

The relation
\begin{linenomath}\begin{equation}\label{eq:rank2}
r_Q=(m-\nu)+\sigma
\end{equation}\end{linenomath}
gives $\nu=m-r_Q+\sigma$. For odd $p$, $r_Q=\operatorname{rank}F$.
For $p=2$, the alternating polar form has even rank
$2h:=m-\nu=r_Q-\sigma$.

\begin{definition}[nondegeneracy]\label{def:ndeg}
We call $Q$ \emph{nondegenerate}
if $\ker Q=\{0\}$, equivalently if $r_{Q}=m$ (the rank of $Q$ equals $m$); by
\eqref{eq:rad} this is also equivalent to $\nu=\sigma$, that is, to $\nu=0$ for $p$ odd
and to $\nu=\sigma\in\{0,1\}$ for $p=2$. A nondegenerate quadratic form may have
a degenerate polar form precisely when
$p=2$ and $\nu=\sigma=1$; to avoid
ambiguity we say that $Q|_{W}$ is \emph{nonsingular} when $\rad(Q|_{W})=\{0\}$, that is,
when $F|_{W}$ is nondegenerate.
\end{definition}

\begin{lemma}[nonsingularity and nondegeneracy]\label{lem:ndeg}
For a subspace $W\le \F_{q^{m}}$ one has $\rad(Q|_{W})=W\cap W^{\perp_{Q}}$. Consequently the
following are equivalent: (i) $Q|_{W}$ is nonsingular, that is $\rad(Q|_{W})=\{0\}$;
(ii) $W\cap W^{\perp_{Q}}=\{0\}$; (iii) $F|_{W}$ is nondegenerate. On the full space,
 $Q$ is nonsingular if and only if $\nu=0$, and then $r_{Q}=m$, $\sigma=0$
and $\ker Q=\{0\}$; conversely $r_{Q}=m$ together with $\sigma=0$ forces $\nu=0$.
In the sense of Definition~\ref{def:ndeg}, $Q$ is nondegenerate if and only if
$\ker Q=\{0\}$, equivalently $r_{Q}=m$; for $p$ odd this coincides with $\nu=0$, while
for $p=2$ it also allows $\nu=1$ with $\sigma=1$.
\end{lemma}

\begin{proof}
The kernel of $w\mapsto F(w,\cdot)|_W$ is exactly
$W\cap W^{\perp_Q}$, proving the three equivalent conditions.
On the full space, the assertions follow from $\nu=\dim\rad(Q)$,
\eqref{eq:rad}--\eqref{eq:rank2} and Lemma~\ref{lem:rad}.
\end{proof}

Choose a complement $U$ of $\rad(Q)$, 
so that
\begin{linenomath}\begin{equation}\label{eq:decomp}
\begin{gathered}
\F_{q^{m}}=\rad(Q)\oplus U,\qquad Q(r+u)=Q(r)+Q(u),\\
F|_{U}\ \text{nondegenerate},\qquad \dim U=m-\nu,
\end{gathered}
\end{equation}\end{linenomath}
Let $\varphi:\F_{q^m}\to U$ be the projection along $\rad(Q)$, so that $\varphi(r+u)=u$ for $r\in\rad(Q)$ and $u\in U$. We identify $U$ with $\F_{q^m}/\rad(Q)$ via the canonical isomorphism. The map $\varphi$ preserves $F$ for both values of $\sigma$. If $\sigma=0$, then $Q$ vanishes on $\rad(Q)$ and $Q(\varphi(x))=Q(x)$, so $Q$ induces a quadratic form on the quotient (see \cite[Section~2.2, Propositions~2 and~3]{LL2022} for odd $p$). If $\sigma=1$, only the polar form descends to the quotient; we use the complement in \eqref{eq:decomp} directly. For $Y\le U$, write $Y^{\perp_F}$ for its orthogonal complement in $(U,F|_U)$. The notation $\perp_Q$ is reserved for the ambient space $\F_{q^m}$. Nondegeneracy of $F|_U$ gives
\[
\dim Y+\dim Y^{\perp_F}=m-\nu,\quad
\rad(F|_{Y^{\perp_F}})=Y\cap Y^{\perp_F}=\rad(F|_Y).
\]
In particular, if $F|_Y$ is nondegenerate, then $U=Y\perp Y^{\perp_F}$.

When $\sigma=0$ the isometry type of
$(U,Q|_{U})$, and hence the invariant $\varepsilon_{Q}$ below,
does not depend on the choice of $U$ \cite[Chapter 6]{LN1997}: any other complement of $\operatorname{rad}(Q)$
is the graph of an $\mathbb F_q$-linear map
from $U$ to $\operatorname{rad}(Q)$.
Since $Q$ vanishes on the radical, the
resulting quadratic spaces are isometric. If $p$ is odd,
diagonalize $Q|_{U}=\sum_{i=1}^{r_{Q}}\lambda_{i}u_{i}^{2}$ and put
$\Delta_{Q}=\prod_{i=1}^{r_{Q}}\lambda_{i}$; following \cite[Lemma 2]{XOM2023} the
\emph{sign} of $Q$ is
\begin{linenomath}\begin{equation}\label{eq:eps}
\varepsilon_{Q}=\begin{cases}
\eta\bigl((-1)^{r_{Q}/2}\Delta_{Q}\bigr),& r_{Q}\ \text{even},\\[1mm]
\eta\bigl((-1)^{(r_{Q}-1)/2}\Delta_{Q}\bigr),& r_{Q}\ \text{odd},
\end{cases}
\end{equation}\end{linenomath}
which is the $\epsilon$ of \cite[Section 3]{K1997} with
$\Delta_{Q}=\det Q$. If $p=2$, write $\varepsilon_U\in\{1,-1\}$ for the \emph{Arf type}
of the nonsingular form $Q|_{U}$ \cite[Proposition~2.4]{K1993}, normalized by
\begin{linenomath}\begin{equation}\label{eq:arf}
\sum_{u\in U}(-1)^{\Tr_{q/2}(tQ(u))}=\varepsilon_U\,q^{h}
\qquad(t\in\F_{q}^{\ast});
\end{equation}\end{linenomath}
the substitution $u=\lambda v$ with $\lambda^{2}=t^{-1}$ gives $tQ(\lambda v)=Q(v)$, so the sum does not depend
on $t$; as character sums factor over orthogonal summands, the Arf type is multiplicative
\emph{for $p=2$}: $\varepsilon_{U}=\varepsilon_{W}\varepsilon_{W'}$ whenever
$U=W\perp W'$ with $W,W'$ nonsingular. 
Set $\varepsilon_Q=\varepsilon_U$ when $p=2$ and $\sigma=0$.
For $p=2$ and $\sigma=1$, on the other hand, $Q$ does not vanish on $\rad(Q)$ and this is exactly the case
excluded above: the type may depend on the complement $U$ (both values occur when
$h\ge1$). It is not needed for \eqref{eq:wan} or \eqref{eq:e0}, since by
\eqref{eq:norm2} such a form is $h$ hyperbolic planes plus a square on the radical,
so $r_{Q}=2h+1$ is odd and the odd-rank rows of both displays are independent of
$\varepsilon_{Q}$; we fix the convention $\varepsilon_{Q}=1$ in this case.
For the zero-dimensional nonsingular quadratic space use $\epsilon_0=1$; its determinant is the empty product $1$ and its character sum equals $1$.

A subspace $S\le\F_{q^{m}}$ is called \emph{totally singular} if $Q|_{S}\equiv0$, and \emph{totally isotropic} if $F|_{S\times S}\equiv0$, equivalently $S\subseteq S^{\perp_{Q}}$. Since $F(s,s')=Q(s+s')-Q(s)-Q(s')$, every totally singular subspace is totally isotropic; when $p$ is odd the converse holds because $2Q(s)=F(s,s)$, whereas for $p=2$ it fails already on $\rad(Q)$ when $\sigma=1$.

The \emph{Witt index} $w$ of $Q$ is the largest dimension of a totally singular
subspace $S\le\F_{q^{m}}$ with $S\cap\ker Q=\{0\}$ (when $\sigma=0$, this is the
Witt index of $(U,Q|_{U})$). Put $a:=r_{Q}-2w$.

\begin{proposition}[normal forms]\label{prop:std}
With $w$ and $a$ as above, $a\in\{0,1,2\}$ and precisely one of the three rows of
\begin{linenomath}\begin{equation}\label{eq:wan}
(w,a)=
\begin{cases}
\bigl(\tfrac{r_{Q}}{2},\,0\bigr),& r_{Q}\ \text{even},\ \varepsilon_{Q}=1,\\[1mm]
\bigl(\tfrac{r_{Q}-1}{2},\,1\bigr),& r_{Q}\ \text{odd},\\[1mm]
\bigl(\tfrac{r_{Q}}{2}-1,\,2\bigr),& r_{Q}\ \text{even},\ \varepsilon_{Q}=-1
\end{cases}
\end{equation}\end{linenomath}
occurs. Moreover, $Q$ is equivalent to $0^{\nu-\sigma}\oplus Q_{0}$, where $Q_{0}$ has
rank $r_{Q}$.\\
(1) If $p$ is odd, $Q_{0}$ is one of
\begin{linenomath}\begin{equation}\label{eq:k97}
\begin{cases}
x_{1}x_{2}+x_{3}x_{4}+\cdots+x_{2w-1}x_{2w}, & r_{Q}=2w,\ \varepsilon_{Q}=1,\\[1mm]
x_{1}x_{2}+x_{3}x_{4}+\cdots+x_{2w-1}x_{2w}+b\,x_{2w+1}^{2}, & r_{Q}=2w+1,\\[1mm]
x_{1}x_{2}+x_{3}x_{4}+\cdots+x_{2w-1}x_{2w}+x_{2w+1}^{2}-z\,x_{2w+2}^{2}, & r_{Q}=2w+2,\ \varepsilon_{Q}=-1,
\end{cases}
\end{equation}\end{linenomath}
where $w$ is the Witt index of \eqref{eq:wan}, $z$ is a fixed
nonsquare of $\F_{q}^{\ast}$ and $b\in\{1,z\}$.\\
(2) If $p=2$, $Q_{0}$ is one of
\begin{linenomath}\begin{equation}\label{eq:norm2}
\begin{cases}
x_{1}x_{2}+\cdots+x_{2h-1}x_{2h}, & \sigma=0,\ \varepsilon_{Q}=1,\\[1mm]
x_{1}x_{2}+\cdots+x_{2h-1}x_{2h}+x_{2h+1}^{2}, & \sigma=1,\\[1mm]
x_{1}x_{2}+\cdots+x_{2h-3}x_{2h-2}+b\bigl(x_{2h-1}^{2}+x_{2h}^{2}\bigr)+x_{2h-1}x_{2h},
& \sigma=0,\ \varepsilon_{Q}=-1,
\end{cases}
\end{equation}\end{linenomath}
where $b\in\F_{q}^{\ast}$ satisfies $\Tr_{q/2}(b)=1$.
\end{proposition}

\begin{proof}
The normal forms are the classifications of
\cite[Proposition 3.1]{K1997} and \cite[Theorem 11.9]{Wan2003}
for odd $p$, and \cite[Theorem~6.30]{LN1997},
\cite[Proposition~2.4]{K1993} and \cite[Lemma~2]{LZW2023} for $p=2$.
For odd $p$, substituting the respective determinants
$(-1)^w$, $b(-1)^w$ and $z(-1)^{w+1}$ (up to square factors)
into \eqref{eq:eps} gives signs $1$, $\eta(b)$ and $-1$.
The odd-rank row represents two isometry classes with the same Witt index.
For $p=2$, the last plane in \eqref{eq:norm2} is anisotropic:
for a nonzero zero with $y\ne0$, substituting $u=bx/y$ leads to
$u^2+u+b^2=0$, impossible since
$\Tr_{q/2}(b^2)=\Tr_{q/2}(b)=1$; if $y=0$, then $x=0$.
The middle row takes its last coordinate along
$r\in\rad(Q)$ with $Q(r)=1$ (Lemma~\ref{lem:rad}).
Thus the residual anisotropic dimensions in the three types are $0,1,2$.
The Witt index theorem \cite[Proposition 7.13, Theorem 8.5,
Corollary 8.12]{EKM2008} now gives \eqref{eq:wan}, also for $\sigma=1$
(where regularity means $\ker Q_0=0$).
\end{proof}

\begin{lemma}[maximal totally singular dimension]\label{lem:e0}
Let $e_{0}:=\max\{\dim S:\ S\le \F_{q^{m}},\ Q|_{S}\equiv0\}$. Then
\begin{linenomath}\begin{equation}\label{eq:e0}
\begin{gathered}
e_{0}=\nu-\sigma+w=
\begin{cases}
m-\frac{r_{Q}}{2},& r_{Q}\ \text{even},\ \varepsilon_{Q}=1,\\[1mm]
m-\frac{r_{Q}+2}{2},& r_{Q}\ \text{even},\ \varepsilon_{Q}=-1,\\[1mm]
m-\frac{r_{Q}+1}{2},& r_{Q}\ \text{odd},
\end{cases}
\end{gathered}
\end{equation}\end{linenomath}
and $e_{0}$ is attained by $\ker Q\oplus T$, where $T\le\F_{q^{m}}$ has dimension $w$,
$T\cap\ker Q=\{0\}$ and $Q|_{T}\equiv0$ (with $T\le U$ when $\sigma=0$); in particular,
if $\sigma=0$ there is a totally singular $H\le \F_{q^{m}}$ with $\rad(Q)\le H$ and
$\dim H=e_{0}$. For $p=2$ only, where $2h=m-\nu=r_{Q}-\sigma$,
\eqref{eq:e0} takes the following form, the three cases being respectively the
first, second and third rows of \eqref{eq:e0} (ordered by
$\sigma=0,\varepsilon_{Q}=1$, then $\sigma=0,\varepsilon_{Q}=-1$, then $\sigma=1$):
\begin{linenomath}\begin{equation}\label{eq:e02}
e_{0}=
\begin{cases}
\nu+h, & \sigma=0,\ \varepsilon_{Q}=1,\\[1mm]
\nu+h-1, & \sigma=0,\ \varepsilon_{Q}=-1,\\[1mm]
\nu-1+h, & \sigma=1,
\end{cases}
\end{equation}\end{linenomath}
and we let $\iota\in\{0,1\}$ be $1$ exactly when $\sigma=0$ and
$\varepsilon_{Q}=-1$, and $0$ otherwise; equivalently $e_{0}=\nu-\sigma+h-\iota$.
\end{lemma}

\begin{proof}
Let $S$ be totally singular and use the projection $\varphi$ in
\eqref{eq:decomp}. Since $S\cap\rad(Q)\subseteq\ker Q$,
\[
\dim S=\dim(S\cap\rad(Q))+\dim\varphi(S)
\le\nu-\sigma+\dim\varphi(S).
\]
If $\sigma=0$, $\varphi$ preserves $Q$, so $\dim\varphi(S)\le w$.
Equality is attained by $\rad(Q)\oplus T$ for a totally singular
$w$-space $T\le U$.
If $\sigma=1$, then $p=2$, $w=h$, and $\varphi(S)$ is isotropic in
the $2h$-dimensional symplectic space $U$, hence has dimension at most $h$.
To attain this bound choose a Lagrangian $L\le U$ and $r_0\in\rad(Q)$
with $Q(r_0)=1$. Lemma~\ref{lem:rad} and its proof show that
$\ell_Q(u)=Q(u)^{2^{e-1}}$ is $\F_q$-linear on $L$.
Set
\[
T=\{u+\ell_Q(u)r_0:u\in L\},\qquad S=\ker Q\oplus T.
\]
Projection onto $U$ identifies $T$ with $L$, so $\dim T=h$ and
$T\cap\ker Q=0$. As $F(r_0,\cdot)=0$,
$Q(u+\ell_Q(u)r_0)=Q(u)+\ell_Q(u)^2=0$.
Thus $S$ is totally singular of dimension $\nu-1+h$.
In both cases $e_0=\nu-\sigma+w$; substituting \eqref{eq:wan}
and \eqref{eq:rank2} yields the displayed formulas.
\end{proof}

For a subspace $H\le \F_{q^{m}}$ and $\kappa\in\F_{q}$ put
$D_{Q}^{\kappa}=\{\,x\in \F_{q^{m}}:\ Q(x)=\kappa\,\}$ and let
\[
N_{Q|_{H}}(\kappa):=\#(H\cap D_{Q}^{\kappa})
=\#\{\,x\in H:\ Q(x)=\kappa\,\}
\]
be the \emph{level count} of $Q|_{H}$; this notation is used for every subspace $H$,
whether $Q|_{H}$ is nonsingular or not.
In Lemma~\ref{lem:level}, $(U,Q|_{U})$ denotes
an arbitrary subspace of $\F_{q^{m}}$ on which $Q|_{U}$ is nonsingular, not
the complement fixed in \eqref{eq:decomp}; for such a subspace $\dim U=R$.

\begin{lemma}[level counts]\label{lem:level}
Let $U\le\F_{q^m}$ have dimension $R\ge0$ with $Q|_U$ nonsingular.
For $R=0$ one has $N_{Q|_U}(\kappa)=\mathbf{1}_{\{\kappa=0\}}$ and $\epsilon_0=1$.
For $R\ge1$ write $\epsilon_R$ for its normalized sign \eqref{eq:eps} when $p$ is odd
and its Arf type \eqref{eq:arf} when $p=2$.
For the complement in \eqref{eq:decomp} with $\sigma=0$,
$R=r_Q$ and $\epsilon_R=\varepsilon_Q$. For $R\ge1$ and $\kappa\in\F_{q}$,
\begin{linenomath}\begin{equation}\label{eq:level}
N_{Q|_{U}}(\kappa)=\begin{cases}
q^{R-1}+(q-1)\epsilon_{R}\,q^{R/2-1},& R\ \text{even},\ \kappa=0,\\
q^{R-1}-\epsilon_{R}\,q^{R/2-1},& R\ \text{even},\ \kappa\neq0,\\
q^{R-1},& R\ \text{odd},\ \kappa=0,\\
q^{R-1}+\epsilon_{R}\,\eta(\kappa)\,q^{(R-1)/2},& R\ \text{odd},\ \kappa\neq0,
\end{cases}
\end{equation}\end{linenomath}
where $\eta$ is the quadratic character of $\F_{q}^{\ast}$; for $p=2$ the rank of the
alternating form $F|_{U}$ is even, so only the first two lines occur. The largest level
count is
\begin{linenomath}\begin{equation}\label{eq:CR}
\mathfrak{C}(R)=
\begin{cases}
1,& R=0,\\
q^{R-1}+q^{(R-1)/2},& R\ \text{odd},\\
q^{R-1}+q^{R/2-1},& R\ \text{even},\ \epsilon_{R}=-1,\\
q^{R-1}+(q-1)q^{R/2-1},& R\ \text{even},\ \epsilon_{R}=1.
\end{cases}
\end{equation}\end{linenomath}
\end{lemma}

\begin{remark}\label{rem:counts}
For odd $p$ the four counts in \eqref{eq:level} are those of
\cite[Proposition 3.1]{K1997}, equivalently \cite[Theorems 6.27 and 6.32]{LN1997} and
\cite[Lemma 2(1)]{XOM2023}; this is the $q$-ary formulation of
\cite[Proposition 1]{L2021}, written in the normalized sign $\epsilon_{R}$. For $p=2$
only the first two lines remain, and they are \cite[Lemma 2(2)]{XOM2023}, the subspace
version of \cite[Proposition~2.4]{K1993} specialised to the nonsingular space $U$ (the
radical contributes no free variable). Maximizing over $\kappa$ (with
$\eta(0)=0$ in the odd-rank case) gives \eqref{eq:CR}, where $\mathfrak{C}(0)=1$ is
the single level of the zero space. The counts extend to arbitrary, possibly singular
subspaces \cite[Lemma 2]{LL2022}.
\end{remark}

\emph{The fibre count.} The next lemma reduces a perturbed quadric on an arbitrary
subspace $S$ to a level count of a quadratic form. For $S=\F_{q^{m}}$ it is
\cite[Proposition 2]{XOM2023} (after dividing
$aQ(x)-\Tr_{q^{m}/q}(cx)=u$ by $a$), so the lemma extends that result
from the full space to arbitrary subspaces $S$; it is the subspace analogue of the
hyperplane--quadric intersection counts of \cite[Section~3]{K1993} and
\cite[Section~3]{K1997}, where the case distinction is indexed by the position of a
single normal vector relative to the radical. The maximization over $S$ carried out in
Section~\ref{sec:ghw} has no counterpart in the correlation problem, where the quadratic
form is fixed by the sequence.

\begin{lemma}[fibre count]\label{lem:fib}
Let $S\le \F_{q^{m}}$ with $\dim_{\F_{q}}S=s$, put $K:=S\cap S^{\perp_{Q}}$, 
$\rho:=\dim K$ and $R:=R_{S}=s-\rho$, the rank of the polar form
$F|_{S}$, and choose
any complement $W\le S$ of $K$, so that $S=K\oplus W$ and $\dim W=R$.
Then $F|_{W}$ is nondegenerate, and for
$c\in\F_{q^{m}}$, $\kappa\in\F_{q}$ put
\[
N(\kappa)=\#\{\,x\in S:\ Q(x)+\Tr_{q^{m}/q}(cx)=\kappa\,\}.
\]
Put $\psi:K\to\F_{q},\; \psi(k)=Q(k)+\Tr_{q^{m}/q}(ck)$ and
\[
Z=\{\,z\in\F_{q}:\ \Tr_{q/p}\bigl(z\psi(k)\bigr)=0\ \text{for all }k\in K\,\}.
\]
Since $F|_{W}$ is nondegenerate, there is $t\in W$ with
$\Tr_{q^{m}/q}(cu)=F(t,u)$ for all $u\in W$. Then the following hold.\\
(i) If $Z=\{0\}$, then $N(\kappa)=q^{s-1}$;\\
(ii) If $Z=\F_{q}$, then $N(\kappa)=q^{\rho}N_{Q|_{W}}(\kappa+Q(t))$;\\
(iii) If $Z=\{0,z_{0}\}$, $z_0\ne 0$, then \begin{linenomath}\begin{equation}\label{eq:Ztwo}
N(\kappa)=q^{s-1}+\epsilon_{R}\,\chi\bigl(-z_{0}(\kappa+Q(t))\bigr)\,q^{s-R/2-1},
\end{equation}\end{linenomath}
where $\chi(a)=(-1)^{\Tr_{q/2}(a)}$ and $\epsilon_{R}$ is the Arf type of
$Q|_{W}$, with the convention $\epsilon_{R}=1$ for $R=0$.

For odd $p$, $Z$ is either $\{0\}$ or $\F_{q}$. Thus (i) and (ii) correspond to $\Tr_{q^{m}/q}(c\,\cdot)|_{K}\not\equiv0$ and
$\Tr_{q^{m}/q}(c\,\cdot)|_{K}\equiv0$, and (iii) is needed only for $p=2$.
For $p=2$ either $Z=\F_{q}$ or $|Z|\le2$, so (i)--(iii) exhaust all
possibilities for $Z$.
Moreover, for $p=2$ and $q\ge4$, $Z=\F_{q}$ holds if and only if
$Q|_{K}\equiv0$ and $\Tr_{q^{m}/q}(c\,\cdot)|_{K}\equiv0$, so case (ii) forces
$K$ to be totally singular.
\end{lemma}

\begin{proof}
Since $S=K\oplus W$ and $F(K,S)=0$, every vector in $\rad(F|_W)$ is orthogonal to $S$, and hence belongs to $K\cap W=\{0\}$. Moreover, $F(K,S)=0$ implies that $Q|_K$ is additive and $\psi$ is $\F_p$-linear; $Z$ is its image annihilator under trace
duality. Write $\chi(a)=\zeta_p^{\Tr_{q/p}(a)}$. By character
orthogonality, splitting $x=k+u$ and translating $u$ by $t$ gives
\[
N(\kappa)=q^{\rho-1}\sum_{z\in Z}\chi(-z(\kappa+Q(t)))
                  \sum_{v\in W}\chi(zQ(v)).
\]
Indeed the $K$-sum is $q^\rho$ for $z\in Z$ and zero otherwise,
and $Q(u)+F(t,u)=Q(u+t)-Q(t)$.
When $p$ is odd, $Q|_K=0$; whenever $Q|_K=0$, $\psi$ is
$\F_q$-linear, giving $Z=\{0\}$ or $\F_q$. If $p=2$ and
$Q(k)\ne0$ for some $k\in K$, then
$\psi(\lambda k)=\lambda^2Q(k)+\lambda\Tr_{q^m/q}(ck)$ has
at most two zeros in $\F_q$. Its image has size at least $q/2$,
so $|Z|\le2$. This proves exhaustion.

The $z=0$ term is $q^{s-1}$, giving (i); for $Z=\F_q$,
orthogonality gives (ii). If $Z=\{0,z_0\}$, then $p=2$ and
the nonsingular even-dimensional form on $W$ has Gauss sum
$\sum_{v\in W}\chi(z_0 Q(v))=\epsilon_R q^{R/2}$ by
\eqref{eq:arf} (scale $v$ by a square root of $z_0^{-1}$).
This gives (iii), including $R=0$, and the two signs occur
equally often as $\kappa$ varies. For $q=2$, (ii) and (iii)
coincide by orthogonality (also for $R=0$).
Finally, $Z=\F_q$ is equivalent to $\psi=0$; for $p=2$, $q\ge4$,
comparing homogeneity at $\lambda\notin\{0,1\}$ forces
$(\lambda^2-\lambda)Q(k)=0$ for all $k\in K$. Thus both
$Q|_K$ and the trace functional vanish, and the converse is immediate.
\end{proof}

\begin{lemma}[structure of a totally isotropic quotient]\label{lem:struct}
Let $X\le\F_{q^m}$ be totally isotropic, $K_0=\varphi(X)$, $\rho_0=\dim K_0$, and let $W\le X^{\perp_Q}$ satisfy $W\cap\rad(Q)=\{0\}$, $\varphi(W)\cap K_0=\{0\}$. Put $R=\dim W$.
\begin{enumerate}
\item[(i)] We have $\varphi(X^{\perp_Q})=K_0^{\perp_F}$ and $\dim X^{\perp_Q}=m-\rho_0$. If $R=m-\nu-2\rho_0$, the natural map $\varphi(W)\to K_0^{\perp_F}/K_0$ is an isomorphism preserving the induced polar forms. If $\rad(Q)\subseteq X$ and $W$ complements $X$ in $X^{\perp_Q}$, then
\[
 R=m+\nu-2\dim X,\qquad \rad(F|_{X\oplus W})=X.
\]
If $\sigma=0$ and $Q|_X=0$, then $K_0$ is totally singular and, when $R=m-\nu-2\rho_0$, the above isomorphism is an isometry of quadratic spaces.
\item[(ii)] Suppose $p$ is odd, $S\le\F_{q^m}$, $X=K=S\cap S^{\perp_Q}$ and $W$ complements $K$ in $S$, as in Lemma~\ref{lem:fib}. Put $s=\dim S$, $\rho=\dim K$, $R=s-\rho$, $K_1=K\cap\rad(Q)$ and $\rho_1=\dim K_1$. Then
\[
 K/K_1\cong K_0=\varphi(S)\cap\varphi(S)^{\perp_F},
\]
where $\rho_0:=\dim K_0\le w$, $\rho_1\le\nu$, $\rho=\rho_1+\rho_0$, and $R+2\rho_0\le r_Q$. Moreover, $\varphi|_W$ is injective, $\varphi(W)\le K_0^{\perp_F}$ and $\varphi(W)\cap K_0=\{0\}$.
\item[(iii)] If $\sigma=0$, $Q|_X=0$ and $R+2\rho_0=r_Q$, then $Q|_W$ is nonsingular and its normalized sign or Arf type satisfies $\epsilon_R=\varepsilon_Q$.
\end{enumerate}
\end{lemma}
\begin{proof}
Since $\ker\varphi=\rad(Q)$ and $\varphi$ preserves $F$, we have $\varphi(X^{\perp_Q})=K_0^{\perp_F}$, of dimension $m-\nu-\rho_0$. As $\rad(Q)\subseteq X^{\perp_Q}$, this gives the dimension formula. The restriction $\varphi|_W$ is injective, and projection onto $K_0^{\perp_F}/K_0$ is injective on $\varphi(W)$ by hypothesis. It is surjective when the dimensions agree and preserves the induced polar forms. If $\rad(Q)\subseteq X$ and $W$ complements $X$ in $X^{\perp_Q}$, then $\rho_0=\dim X-\nu$ and $(X^{\perp_Q})^{\perp_Q}=X+\rad(Q)=X$ \cite[(6.59)]{Hou2018}. The radical and dimension relations follow. If $\sigma=0$ and $Q|_X=0$, then $\varphi$ preserves $Q$, and the quadratic form on $K_0^{\perp_F}$ is constant on cosets of $K_0$, proving the isometry assertion.

For (ii), $\sigma=0$ and $Q|_K=0$ since $p$ is odd; thus $K_0=\varphi(K)$ is totally singular and $\rho_0\le w$.
Since $\varphi$ preserves $F$ and is onto $U$, we have
$\varphi(S^{\perp_Q})=\varphi(S)^{\perp_F}$. If $\varphi(s)=\varphi(t)$ with $s\in S$ and $t\in S^{\perp_Q}$, then $s-t\in\rad(Q)\subseteq S^{\perp_Q}$ and hence $s\in K$. Together with the evident reverse inclusion, this proves the intersection identity. Rank--nullity gives $\rho=\rho_1+\rho_0$. Since $W\cap K=\{0\}$ and $S\cap\rad(Q)\subseteq K$, we have $W\cap\rad(Q)=\{0\}$. If $\varphi(u)=\varphi(k)$ for $u\in W$, $k\in K$, then $u-k\in S\cap\rad(Q)\subseteq K$, and hence $u=0$. The resulting injection into $K_0^{\perp_F}/K_0$ gives $R\le r_Q-2\rho_0$.

For (iii), extend $K_0$ to a Witt decomposition \cite[Lemma~8.10]{EKM2008}
\[
 U=(K_0\oplus K_0')\perp W',\qquad
 W'\cong K_0^{\perp_F}/K_0,
\]
where $K_0\oplus K_0'$ is hyperbolic. By (i), $Q|_W$ is isometric to the nonsingular form on $W'$. A hyperbolic plane has normalized sign and Arf type $+1$. Multiplicativity with an even-dimensional hyperbolic summand gives $\epsilon_R=\varepsilon_Q$, including $R=0$ by convention.
\end{proof}


\subsection{The extremal quantity \texorpdfstring{$M(s)$}{M(s)} and its evaluation}\label{subsec:Ms}

For $0\le s\le m$ put
\begin{linenomath}\begin{equation}\label{eq:Ms}
M(s)=\max_{\substack{S\le\F_{q^{m}}\\ \dim S=s}}\ \max_{c\in\F_{q^{m}}}\ \max_{\kappa\in\F_{q}}
\#\{\,x\in S:\ Q(x)+\Tr_{q^{m}/q}(cx)=\kappa\,\},
\end{equation}\end{linenomath}

The definition holds in both characteristics, and the reduction lemmas of
Section~\ref{sec:ghw} are stated in terms of $M(s)$; Theorem~\ref{thm:Ms}
below evaluates it for every prime power $q$. Since the $q$ level sets
of any fixed pair $(S,c)$ partition $S$, one has $M(s)\ge q^{s-1}$, and
$M(0)=1$. For $Q\equiv0$, taking $c=0$ gives $M(s)=q^s$ for all $s$.

For comparison with \cite{L2021,LL2022,LZW2023}, put
$M_0(s)=\max_{\dim S=s,\,\kappa\in\F_q}N_{Q|_S}(\kappa)$, the envelope
of the fixed-level section extrema. Clearly $M(s)\ge M_0(s)$.
For odd $p$, Lemma~\ref{lem:fib}(i)--(ii) shows that on each fixed $S$
a linear perturbation either gives the uniform count $q^{s-1}$
or translates the level on the nonsingular complement. Since the
largest unperturbed level count is at least $q^{s-1}$, we have
$M(s)=M_0(s)$. In particular, for odd $q$ and rank at least three,
Lemma~\ref{lem:red} gives the exact identity
\[
 M(s)=q^m-d_{m+1-s}(\mathcal{C}_Q),\qquad 0\le s\le m.
\]
Hence the values of $M(s)$ in this range also follow from
\cite[Theorem~3.8]{HLL2025} for prime $q$ and
\cite[Theorem~4.8]{LCL2026} for all odd $q$
by the graph specialization in Section~\ref{sec:intro}. The proof here
is a direct evaluation that also applies to the other characteristic
and low ranks.
In characteristic two the situation differs: for $Q(t)=t^2$ on
$\F_q$ one has $M_0(1)=1$, but $t^2+t=0$ has two roots, so $M(1)=2$.
The two-character contribution in Lemma~\ref{lem:fib}(iii) must
therefore be included in the optimization. The following theorem
gives a unified expression with explicit attainability.

\begin{theorem}[evaluation of $M(s)$]\label{thm:Ms}
Let $q$ be any prime power, let $Q$ have positive rank, let $0\le s\le m$,
and let $e_{0}$ be as in \eqref{eq:e0}. Put
\begin{linenomath}\begin{equation}\label{eq:delta}
\delta_{Q}=\begin{cases}
(q-1)q^{e_{0}-1},& \sigma=0,\ r_{Q}\ \text{even and}\ \varepsilon_{Q}=1,\\[1mm]
q^{e_{0}},& \text{otherwise}.
\end{cases}
\end{equation}\end{linenomath}
Then
\begin{linenomath}\begin{equation}\label{eq:Msclosed}
M(s)=\begin{cases}
q^{s},& 0\le s\le e_{0},\\[1mm]
q^{s-1}+\delta_{Q},& e_{0}<s\le m.
\end{cases}
\end{equation}\end{linenomath}
\end{theorem}

\begin{proof} For $s\le e_0$, taking a totally singular subspace
$S$ of dimension $s$, with $c=0$ and $\kappa=0$,
attains the trivial bound $M(s)\le q^s$ in either
characteristic. Thus $M(s)=q^s$.
Henceforth write $s=e_0+j$ with $j\ge1$.
Put $r_Q=2w+a$ with $a\in\{0,1,2\}$,
so $1\le j\le w+a$ since $s\le m=e_0+w+a$.

\emph{The case of odd $p$.}

\textit{Upper bound.}
Let $S,c,\kappa$ attain $M(s)$ and apply
Lemmas~\ref{lem:fib} and~\ref{lem:struct}(ii), with notation as there.
If $\operatorname{Tr}_{q^m/q}(c\,\cdot)|_K
\not\equiv0$, then
$N(\kappa)=q^{s-1}\le q^{s-1}+\delta_Q$.
Otherwise, by Lemmas~\ref{lem:level} and~\ref{lem:fib},
$N(\kappa)\le q^{\rho_1+\rho_0}\mathfrak{C}(R)$.

By Lemma~\ref{lem:struct}(ii) the feasible dimensions satisfy
$\rho_1\le\nu$, $\rho_0\le w$, $R=s-\rho_1-\rho_0\ge j$,
and $R+2\rho_0\le2w+a$. In particular
$\rho_0\ge w+j-R$ and $R\ge2j-a$.
By \eqref{eq:CR} the objective is
\begin{linenomath}\begin{equation}\label{eq:obj}
q^{\rho_1+\rho_0}\mathfrak C(R)=q^{s-1}+
\begin{cases}
q^{s-(R+1)/2},& R\text{ odd},\\
(q-1)q^{s-R/2-1},&R\text{ even},\ \epsilon_R=1,\\
q^{s-R/2-1},&R\text{ even},\ \epsilon_R=-1.
\end{cases}
\end{equation}\end{linenomath}
For odd $R$, we have $R\ge2j-1$ if $a\in\{1,2\}$ and
$R\ge2j+1$ if $a=0$. Thus the correction is at most
$q^{e_0}$ and $q^{e_0-1}$, respectively, both at most $\delta_Q$.
For even $R$ with $R+2\rho_0=r_Q$, Lemma~\ref{lem:struct}(iii)
forces the ambient sign: if $a=0$, then $R\ge2j$ and the
correction is at most $(q-1)q^{e_0-1}$; if $a=2$, then
$R\ge2j-2$ and it is at most $q^{e_0}$. In the remaining
even-rank case, $R+2\rho_0<2w+a$ implies $R+2\rho_0\le2w$,
so $\rho_0\ge w+j-R$ gives $R\ge2j$. The correction is
at most $(q-1)q^{e_0-1}\le\delta_Q$ regardless of sign.
Hence $M(s)\le q^{s-1}+\delta_Q$.

The following feasible triples attain the bound:
\begin{linenomath}\begin{equation}\label{eq:opt}
(\rho_1,\rho_0,R)=
\begin{cases}
(\nu,w-j,2j),&a=0,\ 1\le j\le w,\\
(\nu,w-j+1,2j-1),&a\in\{1,2\},\ 1\le j\le w+1,\\
(\nu,0,r_Q),&a=2,\ j=w+2.
\end{cases}
\end{equation}\end{linenomath}

\emph{Lower bound: constructions attaining the bound.} We realize each
line of \eqref{eq:opt}. Choose $K_1\le\operatorname{rad}(Q)$ of dimension
$\rho_1$ and $K_0\le U$ totally singular of dimension
$\rho_0$ (possible since $\rho_0\le w$).
By Witt decomposition, write
\[
U=(K_0\oplus K_0')\perp U_0,
\]
where $K_0\oplus K_0'$ is hyperbolic and $U_0$ is
nonsingular of dimension $r_Q-2\rho_0\ge R$.
Diagonalizing $Q|_{U_0}$, choose a nonsingular
subspace $\overline S\le U_0$ of dimension $R$.
When $R=r_Q-2\rho_0$, Lemma~\ref{lem:struct}(iii) forces
its sign to be $\varepsilon_Q$;
otherwise the configuration in \eqref{eq:opt} has odd $R$,
so the sign is immaterial.
Put $S=K_1\oplus K_0\oplus\overline S$.
Then $\operatorname{rad}(F|_S)=K_1\oplus K_0$,
and taking $c=0$ and $\kappa$ maximizing
$N_{Q|_{\overline S}}(\kappa)$, Lemma~\ref{lem:fib} gives
a fibre of size
\[
q^{\rho_1+\rho_0}\mathfrak{C}(R)
=q^{s-1}+\delta_Q.
\]
Indeed, the three rows of \eqref{eq:opt} give respectively the corrections
$(q-1)q^{e_0-1}$, $q^{e_0+j-j}=q^{e_0}$, and
$q^{e_0+w+2-(w+1)-1}=q^{e_0}$.
This proves \eqref{eq:Msclosed}.

\emph{The case $p=2$.}

If $h=0$, then, since $s>e_0$, we have
$r_Q=1$, $s=m$ and $Q=\ell^2$ for some nonzero
linear form $\ell$. Thus $e_0=m-1$ and
$\delta_Q=q^{m-1}$.
Write $x=y+tu$ with $y\in\ker\ell$ and $\ell(u)=1$.
For each $y$, the perturbed equation is monic quadratic in $t$,
so each fibre contains at most $2q^{m-1}$ elements.
Equality is attained by taking $\operatorname{Tr}_{q^m/q}(c\cdot)
=\lambda\ell$ with $\lambda\in\mathbb F_q^*$
and $\kappa=0$.
Hence $M(m)=2q^{m-1}=q^{m-1}+\delta_Q$.
Henceforth assume $h\geq1$.

\emph{Feasible configurations.} Let $S,c,\kappa$ attain $M(s)$, with
$K,W,\rho,R,\psi$ as in Lemma~\ref{lem:fib}; in particular
$\rho=s-R$, $K=\rad(F|_{S})$ and $F|_{W}$ is nondegenerate of dimension
$R$. By that lemma $Z$ is $\{0\}$, $\F_{q}$ or of size $2$; for $q=2$
the last two alternatives coincide, as recorded in the proof of
Lemma~\ref{lem:fib}. We divide the proof into two cases:
$|Z|\le 2$, and $Z=\F_q$ with $q\ge 4$.
These cases are exhaustive; the first includes every possibility when $q=2$.

\emph{Upper bound: $|Z|\le 2$.} If $Z=\{0\}$ the fiber is $q^{s-1}$ by
case~(i), which is smaller than $q^{s-1}+q^{s-R/2-1}$; otherwise
case~(iii) applies, and \eqref{eq:Ztwo} yields
\[
N(\kappa)\le q^{s-1}+q^{s-R/2-1}.
\]
Here $K$ is merely isotropic. Use the projection $\varphi$ defined after
\eqref{eq:decomp}, and put $\rho_{1}=\dim(K\cap\rad(Q))\le\nu$ and
$\rho_{0}=\dim\varphi(K)=\rho-\rho_{1}$. Since $\ker\varphi=\rad(Q)$ and $F|_{W}$ is nondegenerate,
$W\cap\rad(Q)=\{0\}$; as $w-\varphi(w)\in\rad(Q)$ and
$F(\rad(Q),\F_{q^{m}})=0$, the projection $\varphi$ preserves $F$. Hence
$\varphi|_{W}$ is an $F$-preserving isomorphism onto $\varphi(W)\le U$,
which is nondegenerate of dimension $R$; so $\varphi(W)^{\perp_{F}}$ is
symplectic of dimension $2h-R$ and contains the totally isotropic
subspace $\varphi(K)$. A totally
isotropic subspace of a symplectic space has dimension at most half the dimension
of the space; hence
\[
R+2\rho_{0}\le 2h=r_{Q}-\sigma .
\]
Since $\rho=s-R$ and $\rho_{1}\le\nu$, we have
$\rho_{0}=\rho-\rho_{1}=s-R-\rho_{1}\ge s-R-\nu$. Substituting this lower bound
into $R+2\rho_{0}\le2h$ gives $R+2(s-R-\nu)\le2h$, that is,
\[
R\ge 2s-2h-2\nu .
\]
Now $h+\nu-e_{0}=\sigma+\iota\in\{0,1\}$, which is $1$ unless $\sigma=0$ and $\varepsilon_{Q}=1$;
whenever it is $1$, \eqref{eq:delta} gives $\delta_{Q}=q^{e_{0}}$. Hence $R\ge2(s-e_{0})-2$, so
$s-R/2-1\le e_{0}$ and the bound on $N(\kappa)$ above yields
\[
N(\kappa)\le q^{s-1}+q^{s-R/2-1}\le q^{s-1}+q^{e_{0}}=q^{s-1}+\delta_{Q}.
\]
In the remaining case $h+\nu=e_{0}$ (that is, $\sigma+\iota=0$, so
$\sigma=0$ and $\varepsilon_{Q}=1$) the inequality $R\ge2s-2h-2\nu$
reads $R\ge2(s-e_{0})$ directly; hence $s-R/2-1\le e_{0}-1$ and
$N(\kappa)\le q^{s-1}+q^{e_{0}-1}\le q^{s-1}+\delta_{Q}$, since
$\delta_{Q}=(q-1)q^{e_{0}-1}$ by \eqref{eq:delta} and $q\ge2$.

\emph{Upper bound: $Z=\F_{q}$ and $q\ge4$.} By the final clause of
Lemma~\ref{lem:fib} the space $K$ is totally singular; also $R>0$, for
otherwise $S=K$ would be a totally singular subspace of dimension
$s>e_{0}$. By Lemmas~\ref{lem:level} and~\ref{lem:fib},
\[
N(\kappa)\le q^{\rho}\mathfrak{C}(R)=q^{s-1}+c_{R}q^{s-R/2-1},
\]
where $c_{R}=q-1$ if $\epsilon_{R}=1$ and $c_{R}=1$ if
$\epsilon_{R}=-1$. Put $h_{0}=h-\iota$, so that
$e_{0}=\nu-\sigma+h_{0}$. Since $K$ is totally singular,
$\rho_{1}=\dim(K\cap\rad(Q))\le\nu-\sigma$; moreover $\varphi(K)$ is
totally isotropic in $U$, and if $\sigma=0$ then $\varphi$ preserves
$Q$, so $\varphi(K)$ is totally singular; consequently
$\rho_{0}=\dim\varphi(K)\le h_{0}$ in all cases. Combining
$\rho_{0}=s-R-\rho_{1}\ge s-R-(\nu-\sigma)$ with $R+2\rho_{0}\le2h$
gives
\[
R\ge 2s-2h-2(\nu-\sigma)=2(s-e_{0})-2(h-h_{0}).
\]
If $h_{0}=h$, that is, $\sigma=1$ or $\varepsilon_{Q}=1$, then
$R\ge2(s-e_{0})$ and
\[
N(\kappa)\le q^{s-1}+(q-1)q^{s-R/2-1}\le q^{s-1}+(q-1)q^{e_{0}-1}
\le q^{s-1}+\delta_{Q}.
\]
If $h_{0}=h-1$, then $\sigma=0$ and $\varepsilon_{Q}=-1$, and
$R\ge2(s-e_{0})-2$; as $R$ is even, either $R\ge2(s-e_{0})$, in which
case
\[
N(\kappa)\le q^{s-1}+(q-1)q^{e_{0}-1}<q^{s-1}+q^{e_{0}}
=q^{s-1}+\delta_{Q},
\]
or $R=2(s-e_{0})-2$, in which case equality holds throughout the
derivation of the lower bound on $R$: $\rho_{1}=\nu$ and
$R+2\rho_{0}=2h=r_{Q}$; since $\sigma=0$ and $K$ is totally singular,
Lemma~\ref{lem:struct}(iii) gives $\epsilon_{R}=\varepsilon_{Q}=-1$, so
$c_{R}=1$ and
\[
N(\kappa)\le q^{s-1}+q^{s-R/2-1}=q^{s-1}+q^{e_{0}}
=q^{s-1}+\delta_{Q}.
\]
Combining the two cases gives
$M(s)\leq q^{s-1}+\delta_Q$ for $s>e_0$.

\emph{Lower bound.}
We now construct subspaces attaining the
preceding upper bounds for every $s> e_{0}$. The two constructions below
cover all remaining cases: the first applies when $\sigma=0$ and
$j\ge1+\iota$, the second when $\sigma=1$ or when $\sigma=0$,
$\varepsilon_{Q}=-1$ and $j=1$ (then $\iota=1$); these alternatives are
exhaustive because $\iota=1$ exactly when $\sigma=0$ and
$\varepsilon_{Q}=-1$. In both constructions, we choose a totally
isotropic subspace $K$ containing
$\operatorname{rad}(Q)$ and a complement
$W$ of $K$ in $K^{\perp_Q}$.
By Lemma~\ref{lem:struct}(i), the space $S=K\oplus W$
satisfies
\[
\operatorname{rad}(F|_S)=K,\qquad
R=\dim W=m+\nu-2\dim K.
\]

If $\sigma=0$ and $j\ge1+\iota$, put $R=2(j-\iota)$ and $\rho=s-R=e_{0}+2\iota-j=\nu+h+\iota-j$;
then $\rho+R=s$ and $2\nu+2h-2\rho=R$. 
Let $K_{0}\le U$ be totally singular of dimension
$h-R/2=h-j+\iota$ (between $0$ and the Witt index $h-\iota$,
since $1+\iota\le j\le h+\iota$) and put $K=\operatorname{rad}(Q)\oplus K_0$
and take $S=K\oplus W$ as above.
By Lemma~\ref{lem:struct}(iii), $\epsilon_{R}=\varepsilon_{Q}$.
With $c=0$ we have $Z=\F_{q}$, and case~(ii) of Lemma~\ref{lem:fib} with $\kappa$
maximizing $N_{Q|_{W}}$ gives, by \eqref{eq:CR},
\[
N(\kappa)=q^{\rho}\mathfrak{C}(R)=q^{s-1}+c_{\iota}q^{s-R/2-1}=q^{s-1}+\delta_{Q},
\]
where $c_{\iota}=q-1$ for $\iota=0$ and $c_{\iota}=1$ for $\iota=1$; since
$s-R/2-1=e_{0}+\iota-1$, the term $c_{\iota}q^{s-R/2-1}$ is $(q-1)q^{e_{0}-1}$ or
$q^{e_{0}}$, the two cases of \eqref{eq:delta}.

If $\sigma=1$, or $\sigma=0$, $\varepsilon_{Q}=-1$ and $j=1$, put $\rho=2e_{0}+2-s$ and
$R=2(s-e_{0}-1)$, so that $\rho+R=s$ and $\nu\le\rho\le e_{0}+1=\nu+h$. Let $L\le U$ be
Lagrangian and put $E=\rad(Q)\oplus L$; this is totally isotropic of dimension
$\nu+h=e_{0}+1$ and, since $e_{0}=\nu+h-1$ here, not totally singular by \eqref{eq:e02}.
As $F|_{E}\equiv0$, $\ell_{Q}(x)=Q(x)^{2^{e-1}}$ is $\F_{q}$-linear on $E$ with
$\ell_{Q}(x)^{2}=Q(x)$ (as in the proof of Lemma~\ref{lem:rad}), so
$E_{0}:=\ker(Q|_{E})$ is a totally singular $\F_{q}$-hyperplane of $E$ of dimension
$e_{0}$ containing $\ker Q$. Choose $k\in E$ with $Q(k)=:a\neq0$, taking $k\in\rad(Q)$
when $\sigma=1$, and let $K_{0}\le E_{0}$ have dimension $\rho-1$ and contain $\ker Q$
(possible as follows: $\rho-1=e_{0}+1-j\le e_{0}$ since $j\ge1$,
while $e_{0}=\nu-\sigma+h-\iota$ gives $\rho-1\ge\nu-\sigma$ exactly when
$j\le h-\iota+1$; for $\sigma=1$ (then $\iota=0$) this is
$j\le h+1=w+a$, and for $\sigma=0$, $\varepsilon_{Q}=-1$, $j=1$
(then $\iota=1$) it is $j\le h$). Then $K=\langle k\rangle\oplus K_0$ is totally
isotropic of dimension $\rho$. It contains $\operatorname{rad}(Q)$:
if $\sigma=0$, then $\operatorname{rad}(Q)=\ker Q\subseteq K_0$;
if $\sigma=1$, then $\operatorname{rad}(Q)=\ker Q\oplus\langle k\rangle
\subseteq K$.
Here $m+\nu-2\rho=2(j-1)=R$, so $S=K\oplus W$ has dimension $s$,
also when $R=0$.

For $\lambda\in\F_{q}$ and $y\in K_{0}$, since $F(k,y)=0$ and $Q(y)=0$,
\[
\psi(\lambda k+y)=\lambda^{2}a+\lambda b+\ell'(y),\qquad
b=\Tr_{q^{m}/q}(ck),\quad \ell'=\Tr_{q^{m}/q}(c\,\cdot)|_{K_{0}}.
\]
The set $H=\{\lambda^{2}a+\lambda b:\lambda\in\F_{q}\}$ is the image of an
$\F_{2}$-linear map with kernel $\{0,b/a\}$, hence an $\F_{2}$-hyperplane of
$\F_{q}$ whenever $b\neq0$. Since $c\mapsto\Tr_{q^{m}/q}(c\,\cdot)|_{K}$ is
onto $K^{*}=\langle k\rangle^{*}\oplus K_{0}^{*}$, choose $c$ with
$b\neq0$ and $\ell'=0$; then $\psi(K)=H$, so $|\psi(K)|=q/2$ and $|Z|=2$
(for $q=2$ this says $Z=\F_{q}$); choosing $\kappa$ with
$\chi(-z_{0}(\kappa+Q(t)))=\epsilon_{R}$ in the exact count \eqref{eq:Ztwo}
gives
\[
N(\kappa)=q^{s-1}+q^{s-R/2-1}=q^{s-1}+q^{e_{0}}=q^{s-1}+\delta_{Q}.
\]

\end{proof}

\section{Parent-code weight hierarchies}\label{sec:ghw}

The message spaces are $P=\F_q\times\F_{q^m}$ and
$P'=\F_q\times\F_{q^m}\times\F_q$, with the evaluations
\eqref{eq:cq1} and \eqref{eq:cq2}. They are identified with
their codes except when $Q=0$ or $(q,r_Q)=(2,1)$:
indeed, a nontrivial relation $aQ(x)=\Tr_{q^m/q}(bx)$
requires $a\ne0$ by trace duality, and for $Q\ne0$ the
homogeneity of $Q$ then forces $q=2$ and $Q$ linear,
equivalently $r_Q=1$. Evaluation at $0$ shows the same
for the primed parametrization. In these exceptions the
quadratic term is redundant. The codes are the linear trace
code and the first-order Reed--Muller code, respectively;
their shared weights are $q^m-q^{m-r}$ for $1\le r\le m$,
with $d_{m+1}(\mathcal C'_Q)=q^m$. Indeed $r$ independent affine
messages either have no common zero or, after translation to a common
zero, give $r$ independent linear functionals. The latter attain
$q^{m-r}$ common zeros for $r\le m$.
Their respective weight enumerators are
$1+(q^m-1)z^{q^m-q^{m-1}}$ and
$1+q(q^m-1)z^{q^m-q^{m-1}}+(q-1)z^{q^m}$.
Henceforth in this section assume $r_Q\ge1$ and $(q,r_Q)\ne(2,1)$.

\subsection{The code \texorpdfstring{$\mathcal{C}_{Q}$}{C\_Q}}\label{subsec:CQ}

Recall the code
\begin{linenomath}\begin{equation}\label{eq:cq1}
\mathcal{C}_{Q}=\bigl\{\,c_{a,b}=(\,aQ(x)-\Tr_{q^{m}/q}(bx)\,)_{x\in\F_{q^{m}}^{\ast}}\ :\
(a,b)\in P:=\F_{q}\times\F_{q^{m}}\,\bigr\}.
\end{equation}\end{linenomath}
For $(a,b)\in P$ define
\begin{linenomath}\begin{equation}\label{eq:Zab}
Z(a,b)=\#\{\,x\in\F_{q^{m}}:\ aQ(x)-\Tr_{q^{m}/q}(bx)=0\,\}.
\end{equation}\end{linenomath}
Since $Q(0)=\Tr_{q^{m}/q}(0)=0$, the coordinate $x=0$ would be a zero of every
codeword; as $\mathcal{C}_{Q}$ is punctured at $x=0$,
\begin{linenomath}\begin{equation}\label{eq:wtZ}
\wt(c_{a,b})=(q^{m}-1)-(Z(a,b)-1)=q^{m}-Z(a,b).
\end{equation}\end{linenomath}

\begin{proposition}[dimension and zero counts]\label{prop:wd}
Let $r_{Q}\ge1$ with $(q,r_{Q})\neq(2,1)$. Then
$\mathcal{C}_{Q}$ is a $[q^{m}-1,m+1]_{q}$ code with at most three nonzero weights. Let
\[
(\ker Q)^{\perp_{\Tr}}=\{\,b\in\F_{q^{m}}:\ \Tr_{q^{m}/q}(br)=0\ \text{for all }r\in\ker Q\,\}
\]
be the orthogonal complement of $\ker Q$ with respect to the trace pairing; it has
dimension $r_{Q}$, and the annihilator $\rad(Q)^{\perp_{\Tr}}$ of $\rad(Q)$ has
codimension $\sigma$ in it. Then
\[
Z(a,b)=\begin{cases}
q^{m},& (a,b)=(0,0),\\
q^{m-1},& a=0,\ b\neq0,\ \text{or } a\neq0,\ b\notin(\ker Q)^{\perp_{\Tr}},\\
q^{\nu}\,N_{Q|_{U}}(\kappa(a,b)),& a\neq0,\ b\in\rad(Q)^{\perp_{\Tr}},\ \sigma=0,\\
q^{m-1}+\epsilon(a,b)\,q^{m-(r_{Q}+1)/2},& a\neq0,\ b\in(\ker Q)^{\perp_{\Tr}},\ \sigma=1,
\end{cases}
\]
where, in the last branch, $\epsilon(a,b)\in\{0,\pm1\}$ vanishes exactly when
$b\in\rad(Q)^{\perp_{\Tr}}$, and $\kappa(a,b)\in\F_{q}$ is the level
$\kappa+Q(t)$ of case~(ii) of Lemma~\ref{lem:fib} in the specialization below
(equivalently, the value obtained by completing the square in
$aQ|_{U}(u)-\Tr_{q^{m}/q}(bu)$, $u\in U$). Counting the pairs $(a,b)$ giving
each value of $\kappa$ or $\epsilon$ reproduces the weight distribution of
$\mathcal{C}_{Q}$ of \cite[Theorem~5]{XOM2023}. For $a\ne0$, allowing a constant term shifts the level of the quadratic equation; the affine case $a=0$ is handled separately. This gives \cite[Theorem~4]{XOM2023}.
\end{proposition}

\begin{proof}
The dimension follows from injectivity. For $a=0$, trace duality
gives the first two counts. For $a\ne0$ apply Lemma~\ref{lem:fib}
with $S=\F_{q^m}$, perturbation $-a^{-1}b$, $\kappa=0$,
$K=\rad(Q)$ and $W=U$ in \eqref{eq:decomp}.
If $b\notin(\ker Q)^{\perp_{\Tr}}$, the perturbation maps
$\ker Q$ onto $\F_q$, so $Z=\{0\}$. If
$\sigma=0$ and $b\in\rad(Q)^{\perp_{\Tr}}$, then $\psi=0$,
giving case (ii). The counts in \eqref{eq:level} yield at most
three nonzero weights including the linear weight.
For $\sigma=1$ and $b\in(\ker Q)^{\perp_{\Tr}}$,
write $K=\ker Q\oplus\F_q r$ with $Q(r)=1$.
Then $\psi(\lambda r+k)=\lambda^2-a^{-1}\lambda\Tr_{q^m/q}(br)$
for $k\in\ker Q$. If the linear coefficient vanishes, this is
surjective; otherwise its image has size $q/2$, giving
$|Z|=2$ and the correction $\pm q^{m-(r_Q+1)/2}$
by \eqref{eq:Ztwo} (also for $q=2$). This gives the last branch.
\end{proof}

We now turn to the weight hierarchy. Let $H\le P$ be an $r$-dimensional $\F_{q}$-subspace
and, using the full (non-punctured) coordinate set, define
\begin{linenomath}\begin{equation}\label{eq:NHr}
N_{\F_{q^{m}}}(H)=\#\{\,x\in\F_{q^{m}}:\ aQ(x)-\Tr_{q^{m}/q}(bx)=0\ \text{for all }(a,b)\in H\,\}.
\end{equation}\end{linenomath}
Because $x=0$ is a common zero, the quantity in Lemma~\ref{lem:ghw} for
$\mathcal{C}_{Q}$ is $N(H)=N_{\F_{q^{m}}}(H)-1$, and therefore
$d_{r}(\mathcal{C}_{Q})=q^{m}-\max_{H}N_{\F_{q^{m}}}(H)$. Recall the extremal
quantity $M(s)$ of \eqref{eq:Ms}, defined in Section~\ref{subsec:Ms} and evaluated in
Theorem~\ref{thm:Ms}; with the trace functionals of Section~\ref{subsec:quad} it has
exactly the form used below.

\begin{lemma}[reduction theorem]\label{lem:red}
For $1\le r\le m+1$,
\[
\max_{\dim H=r}N_{\F_{q^{m}}}(H)=M(m-r+1),
\]
and consequently $d_{r}(\mathcal{C}_{Q})=q^{m}-M(m-r+1)$.
\end{lemma}

\begin{proof}
If the $a$-projection of $H$ is zero, its $r$ independent
linear equations give $q^{m-r}\le M(m-r+1)$ common zeros.
Otherwise write $H=\F_q(1,b_0)\oplus(\{0\}\times K_b)$ with
$\dim K_b=r-1$. Then $S=K_b^{\perp_{\Tr}}$ has dimension
$s=m-r+1$, and the common zeros are $x\in S$ with
$Q(x)-\Tr_{q^m/q}(b_0x)=0$, at most $M(s)$.

Conversely, choose $S,c,\kappa$ attaining $M(s)$ and a point
$x_0$ in the maximizing fibre. Translation by $x_0$ changes the
fibre to the zero set of
$Q(y)+\Tr_{q^m/q}(cy)+F(x_0,y)$ on $S$.
By trace duality the last two terms equal
$-\Tr_{q^m/q}(b_0y)$ for a suitable $b_0$. Taking
$K_b=S^{\perp_{\Tr}}$ in the construction above attains $M(s)$
with surjective $a$-projection.
\end{proof}

\begin{theorem}[parent hierarchy]\label{thm:main}
Let $q$ be any prime power, $Q$ have rank $r_{Q}\ge1$ with
$(q,r_{Q})\neq(2,1)$, and $e_{0}$ and
$\delta_{Q}$ be as in \eqref{eq:e0} and \eqref{eq:delta}. Then for $1\le r\le m+1$,
\begin{linenomath}\begin{equation}\label{eq:drCQ}
d_{r}(\mathcal{C}_{Q})=
\begin{cases}
q^{m}-q^{m-r}-\delta_{Q},& 1\le r\le m-e_{0},\\[1mm]
q^{m}-q^{m+1-r},& m-e_{0}+1\le r\le m+1.
\end{cases}
\end{equation}\end{linenomath} 
In particular $d_{m+1}(\mathcal{C}_{Q})=q^{m}-1$. 
\end{theorem}

\begin{proof}
Put $s=m-r+1$; then $d_{r}=q^{m}-M(s)$ by Lemma~\ref{lem:red}. If
$r\ge m-e_{0}+1$ then $s\le e_{0}$ and Theorem~\ref{thm:Ms} gives
$M(s)=q^{s}=q^{m-r+1}$, the second line of \eqref{eq:drCQ}. If $r\le m-e_{0}$
then $s\ge e_{0}+1$ and $M(s)=q^{s-1}+\delta_{Q}=q^{m-r}+\delta_{Q}$, the
first line. For $r=m+1$ one has $M(0)=1$, so $d_{m+1}=q^{m}-1$.
\end{proof}

In the graph specialization of Section~\ref{sec:intro},
the ambient dimension in \cite[Theorem 3.8]{HLL2025} is $m+1$
and $R_f=r_Q$. For $r_Q=2h$, their determinant sign $\varepsilon_f$
satisfies $\varepsilon_Q=\eta((-1)^h)\varepsilon_f$.
With these identifications their three formulas agree with
\eqref{eq:drCQ}, as does \cite[Theorem 4.8]{LCL2026}.
Both results assume rank at least three.

\begin{corollary}\label{cor:d1}
Let $Q:\F_{q^m}\to\F_q$ have rank $r_Q\ge1$ with $(q,r_Q)\ne(2,1)$. Then
\[
 d_1(\mathcal{C}_Q)=q^m-q^{m-1}-\delta_Q,
\]
in agreement with \cite[Theorem~5]{XOM2023}.
\end{corollary}
\begin{proof}
For $r_Q\ge1$, \eqref{eq:e0} gives $e_0\le m-1$, so the first branch of \eqref{eq:drCQ} applies at $r=1$.
\end{proof}
Many of the codes are minimal, and some attain the Griesmer bound; see \cite{XOM2023}.

The following examples illustrate Theorem~\ref{thm:main}.
In each example the weight hierarchy of $\mathcal{C}_{Q}$ follows from
the theorem and can also be verified by direct computation in Magma.

\begin{example}\label{ex:1}
For $(q,m)=(3,2)$, $Q(x)=\Tr_{9/3}(x^4)$ is nonsplit of rank two by \cite[Proposition 6]{CM2023}, with $e_0=0$, $\delta_Q=1$ and hierarchy $(5,7,8)$. For $Q(x)=\Tr_{9/3}(x^2)$ the form is split with $e_0=1$, $\delta_Q=2$ and hierarchy $(4,6,8)$.
\end{example}

\begin{example}\label{ex:txf}
Let $(q,m)=(3,4)$, and let $\beta$ be a root of the primitive polynomial $x^4+2x^3+2$ over $\F_3$. The forms $Q_u(x)=\Tr_{81/3}(ux^2)$, $u=1,\beta$, have rank four and signs $-1,1$ by \cite[Corollary 1]{TXF2017}. Their respective $(e_0,\delta_Q)$ are $(1,3),(2,6)$, yielding $(51,69,75,78,80)$ and $(48,66,72,78,80)$. These are the previously known graph codes of \cite[Examples 3.4 and 3.5]{HLL2025}.
\end{example}

\begin{example}\label{ex:even3}
Take $q=4$, $m=4$, $\omega^2+\omega+1=0$, and let $\alpha^2+\alpha+\omega=0$ in $\F_{16}$. For $Q_\beta(x)=\Tr_{256/4}(\beta x^2+x^5)$ the polar radical is $\F_{16}$, since $x^4+x^{64}=0$ exactly there. On $\F_{16}$ the restriction is $\Tr_{16/4}((\beta+\beta^{16})x^2)$, nonzero for $\beta\notin\F_{16}$ by trace duality and bijective squaring; hence $\sigma=1$, $e_0=2$, $\delta_Q=16$; the hierarchy is $(176,224,240,252,255)$. For $\beta=\omega$, put $t=x+x^{16}$; then
$Q_\omega(x)=t^5+\omega\Tr_{16/4}(t)^2$.
Since $\alpha^5=\omega$ and $\Tr_{16/4}(\alpha)=1$, the induced two-dimensional form has a nonzero singular vector and is split. Thus $\sigma=0$, $(e_0,\delta_Q)=(3,48)$ and the hierarchy is $(144,192,240,252,255)$.
\end{example}

\subsection{The code \texorpdfstring{$\mathcal{C}_{Q}'$}{C\_Q'}}\label{subsec:CQp}

Recall
\begin{linenomath}\begin{equation}\label{eq:cq2}
\mathcal{C}_{Q}'=\bigl\{\,c_{a,b,c}=(\,aQ(x)-\Tr_{q^{m}/q}(bx)+c\,)_{x\in\F_{q^{m}}}\ :\
(a,b,c)\in P':=\F_{q}\times\F_{q^{m}}\times\F_{q}\,\bigr\}.
\end{equation}\end{linenomath}
For $r_{Q}\ge1$ with $(q,r_{Q})\neq(2,1)$ this is a $[q^{m},m+2]_{q}$ code
with at most four nonzero weights; its weight
distribution is given in \cite[Theorem~4]{XOM2023}. For a subspace $H\le P'$ let
\[
N_{\F_{q^{m}}}'(H)=\#\{\,x\in\F_{q^{m}}:\ aQ(x)-\Tr_{q^{m}/q}(bx)+c=0\ \text{for all }(a,b,c)\in H\,\}.
\]

\begin{lemma}\label{lem:redprime}
For $1\le r\le m+1$,
$\max_{\dim H=r}N_{\F_{q^{m}}}'(H)=M(m-r+1)$.
\end{lemma}

\begin{proof}
Any subspace of primed messages with a common zero $x_0$ can
be translated by $x\mapsto x+x_0$ to one vanishing at $0$:
the quadratic identity $Q(x+x_0)=Q(x)+F(x,x_0)+Q(x_0)$
shows that translation is an invertible linear transformation
of the message space. Vanishing at $0$ means $c=0$.
Thus translation preserves the number of common zeros, and
Lemma~\ref{lem:red} bounds it by $M(m-r+1)$.
The same lemma supplies a subspace with $c=0$ attaining this
positive maximum; subspaces with no common zero cannot exceed it.
\end{proof}

\begin{theorem}\label{thm:mainprime}
Let $r_{Q}\ge1$ with $(q,r_{Q})\neq(2,1)$. For $1\le r\le m+1$,
$d_{r}(\mathcal{C}_{Q}')=d_{r}(\mathcal{C}_{Q})$, with $d_{r}(\mathcal{C}_{Q})$ given
by \eqref{eq:drCQ}; moreover $d_{m+2}(\mathcal{C}_{Q}')=q^{m}$.
\end{theorem}

\begin{proof}
By Lemma~\ref{lem:ghw}, $d_{r}(\mathcal{C}_{Q}')=q^{m}-\max_{H}N_{\F_{q^{m}}}'(H)$; combining
Lemma~\ref{lem:redprime} with Theorem~\ref{thm:Ms} gives exactly~\eqref{eq:drCQ}. For
$r=m+2$, $H=P'$ and no coordinate can be a common zero (the constant coordinate $c$
ranges over all of $\F_{q}$), so $N_{\F_{q^{m}}}'(P')=0$ and $d_{m+2}=q^{m}$.
\end{proof}

For $q=2$ and polar rank $2h>0$, \eqref{eq:delta} gives
$\delta_Q=2^{m-h-1}$; $e_0=m-h$ in the split case and
$m-h-1$ otherwise. In the latter cases the formulas agree
at $r=h+1$. Hence the common hierarchy is
$2^m-2^{m-r}-2^{m-h-1}$ for $1\le r\le h$ and
$2^m-2^{m-r+1}$ for $h<r\le m+1$, exactly
\cite[Theorem 26]{CLWZ2026} for the primed code, with $N=m$
in their notation. The unprimed code is its shortening
at the origin. Lemma~\ref{lem:redprime} explains the common
levels for every $q$; it does not directly imply the analogous
descent result, since a common zero in one trace coordinate
need not be a common zero of the entire descent block.

The following examples list the weight hierarchies of both
$\mathcal{C}_{Q}$ and $\mathcal{C}_{Q}'$ given by
Theorems~\ref{thm:main} and~\ref{thm:mainprime}.
The results in each example can also be verified by direct computation in Magma.

\begin{example}\label{ex:xom}
For the norm $Q(x)=x^{q+1}$ on $\F_{q^2}$, we have rank two, sign $-1$, $(e_0,\delta_Q)=(0,1)$. The Griesmer-optimal parent codes of \cite[Example 1]{XOM2023} have hierarchies $(11,14,15)$ and $(11,14,15,16)$ for $q=4$, and $(599,623,624)$ and $(599,623,624,625)$ for $q=25$, respectively.
\end{example}

\begin{example}\label{ex:even2}
Let $q=2$, $m=3$ and $w^3+w+1=0$. The form $Q(x)=\Tr_{8/2}(x^2+w^3x^3)$ is equivalent to $x_1x_2$, with $(e_0,\delta_Q)=(2,2)$. The two hierarchies are $(2,4,6,7)$ and $(2,4,6,7,8)$.
\end{example}

\begin{example}\label{ex:even4}
Let $q=2$ and $Q(x,y)=\Tr_{2^t/2}(xy)$ on $\F_{2^t}\times\F_{2^t}$, $t\ge1$. Here $e_0=t$, $\delta_Q=2^{t-1}$ and $m=2t$. For $t=3$, the hierarchies are $(28,44,52,56,60,62,63)$ and $(28,44,52,56,60,62,63,64)$.
\end{example}

\begin{example}\label{ex:even5}
For the binary trace forms $Q_{10}=\Tr_{16/2}(wx^3)$, $Q_{14}=\Tr_{32/2}(wx^3)$ and $Q_{18}=\Tr_{16/2}(w^3x^3)$ of \cite[Examples 10, 14 and 18]{LZW2023}, with $w$ primitive in the respective fields, the types are I, III and II and $(e_0,\delta_Q)$ are $(2,2),(2,4),(2,4)$, respectively. The unprimed hierarchies are $(6,10,12,14,15)$, $(12,20,24,28,30,31)$ and $(4,8,12,14,15)$; append $2^m$ for each primed hierarchy. The fixed-level defining-set codes in \cite{LZW2023} are different codes.
\end{example}

\section{Weight hierarchies of the descended \texorpdfstring{$\F_{p}$}{F\_p}-codes}\label{sec:desc}

This section determines the generalized Hamming weights of the descended codes
$\mathcal{C}_{Q,N}$ and $\mathcal{C}_{Q,N}'$. Unless otherwise specified, we
retain the standing nonexceptional assumptions of Section~\ref{sec:ghw}.
The corresponding parent hierarchies are given in
Theorems~\ref{thm:main} and~\ref{thm:mainprime}.
For $p=2$, the condition $N\mid p-1$ forces $N=1$, and
the image of $\Psi_1$ is the binary simplex code
\cite[Proposition~3(1)]{XOM2023}. For $q=2$, $\Psi_1$ is the identity;
for $p=2$ and $e>1$, the descent gives binary codes with a different alphabet
from their parent codes. The descended hierarchies in the two exceptional
cases of Section~\ref{sec:ghw} are recorded together after Theorem~\ref{thm:desc}.

\subsection{The descent construction}\label{subsec:descdef}

We recall the construction of \cite[Definition 5]{XOM2023}. Let $N$ be a divisor of $p-1$ with
$\gcd\bigl(N,\frac{q-1}{p-1}\bigr)=1$, set
\begin{linenomath}\begin{equation}\label{eq:n0}
n_{0}=\frac{q-1}{N},
\end{equation}\end{linenomath}
let $\theta$ be a primitive $n_{0}$-th root of unity in $\F_{q}$ and let
$G=\langle\theta\rangle\le\F_{q}^{\ast}$. Define the $\F_{p}$-linear map
\[
\Psi_{N}:\F_{q}\longrightarrow\F_{p}^{\,n_{0}\times1},\qquad
\gamma\longmapsto\bigl(\Tr_{q/p}(\gamma\theta^{i})\bigr)^{\mathrm{T}}_{0\le i<n_{0}}.
\]
For a word $c=(c_1,\ldots,c_n)$, $\Psi_N(c)$ denotes the vertical
stack of $\Psi_N(c_1),\ldots,\Psi_N(c_n)$ in $\F_p^{nn_0\times1}$.
Indexed tuples of descended symbols below are understood in this sense.
By \cite[Proposition 3]{XOM2023}, $\Psi_{N}$ is injective and
$\mathcal{C}_{N}=\operatorname{Im}\Psi_{N}$ is an
$[\,n_{0},\,e,\,(p-1)p^{e-1}/N\,]_{p}$ constant-weight code. The descended codes are
\begin{linenomath}\begin{equation}\label{eq:desc}
\begin{aligned}
\mathcal{C}_{Q,N}&=\bigl\{\,(\,\Psi_{N}(aQ(x)-\Tr_{q^{m}/q}(bx))\,)_{x\in\F_{q^{m}}^{\ast}}\ :\
(a,b)\in P\,\bigr\},\\
\mathcal{C}_{Q,N}'&=\bigl\{\,(\,\Psi_{N}(aQ(x)-\Tr_{q^{m}/q}(bx)+c)\,)_{x\in\F_{q^{m}}}\ :\
(a,b,c)\in P'\,\bigr\},
\end{aligned}
\end{equation}\end{linenomath}
of lengths $L=(q^{m}-1)n_{0}$ and $L'=q^{m}n_{0}$. For $r_Q\ge1$ and $(q,r_Q)\ne(2,1)$ their $\F_p$-dimensions are $e(m+1)$ and $e(m+2)$, respectively.

\begin{lemma}\cite[Lemma 4.1]{LSS}\label{lem:trans}
$\F_{p}^{\ast}$ acts transitively by multiplication on $\F_{q}^{\ast}/G$; the stabilizer
of any coset has order $(p-1)/N$.
\end{lemma}


For an $\F_{p}$-subspace $V$ of $P$ or $P'$ and a coordinate $(x,i)$, put
\[
f_{x,i}(v)=\Tr_{q/p}\bigl(\theta^{i}\,g_{v}(x)\bigr),\qquad
g_{v}(x)=aQ(x)-\Tr_{q^{m}/q}(bx)+c,
\]
where $v=(a,b,c)$ for $P'$ and $c=0$ for $v=(a,b)\in P$. Thus $f_{x,i}$ is an $\F_{p}$-linear functional on the message space. By
Lemma~\ref{lem:ghw} (over $\F_{p}$),
\begin{linenomath}\begin{equation}\label{eq:NV}
N(V)=\#\{\,(x,i):\ f_{x,i}(v)=0\ \text{for all }v\in V\,\}.
\end{equation}\end{linenomath}

\subsection{The prime-field case \texorpdfstring{$q=p$}{q=p}}\label{subsec:prime}

When $e=1$, $\Tr_{q/p}$ is the identity and
$\Psi_{N}(\gamma)=\gamma\cdot(\theta^{i})^{\mathrm{T}}_{0\le i<n_{0}}$: the descended code is the
parent code with each coordinate repeated $n_{0}$ times and scaled by the nonzero
constants $\theta^{i}$.

\begin{theorem}[prime field]\label{thm:primefield}
Let $q=p$, let $r_{Q}\ge1$ with $(q,r_{Q})\neq(2,1)$, and let $N$ be a
divisor of $p-1$. Then for every
$1\le r\le m+1$,
\[
d_{r}(\mathcal{C}_{Q,N})=n_{0}\,d_{r}(\mathcal{C}_{Q}),\qquad
d_{r}(\mathcal{C}_{Q,N}')=n_{0}\,d_{r}(\mathcal{C}_{Q}'),
\]
and $d_{m+2}(\mathcal{C}_{Q,N}')=n_{0}\,d_{m+2}(\mathcal{C}_{Q}')$.
\end{theorem}

\begin{proof}
The displayed formula for $\Psi_N$ repeats each coordinate $n_0$ times,
up to multiplication by nonzero scalars. Thus the support of every
subcode is multiplied by $n_0$, while its dimension is unchanged.
Minimizing over subcodes proves both identities.
\end{proof}

\subsection{A master identity for \texorpdfstring{$N=1$}{N=1}}\label{subsec:master}

Take $N=1$, so $G=\F_q^*$ and $n_0=q-1$.
For every $r$-dimensional $\F_p$-subcode $D$, double counting nonzero
coordinate entries gives
\begin{linenomath}\begin{equation}\label{eq:supportcount}
|\Supp(D)|=\frac{1}{(p-1)p^{r-1}}\sum_{u\in D}\wt(u).
\end{equation}\end{linenomath}
Indeed, each supported coordinate defines a nonzero linear functional
on $D$, nonzero on exactly $(p-1)p^{r-1}$ elements.
The following identity is independent of the quadratic-form construction.
Write $Z(v)=\#\{x\in\F_{q^m}:g_v(x)=0\}$ for either code.

\begin{theorem}[master identity]\label{thm:master}
Let $N=1$ and let $V$ be an $r$-dimensional $\F_{p}$-subspace of $P$.
Assume $r_Q\ge1$, $(q,r_Q)\neq(2,1)$ and $1\le r\le e(m+1)$.
Then
\begin{linenomath}\begin{equation}\label{eq:master}
N(V)=\frac{q}{p^{r}}\sum_{v\in V}Z(v)-q^{m}-(q-1),
\end{equation}\end{linenomath}
and therefore
\begin{linenomath}\begin{equation}\label{eq:drdesc}
d_{r}(\mathcal{C}_{Q,1})=q^{m+1}-\frac{q}{p^{r}}\,
\Sigma_{\max}(r),\qquad
\Sigma_{\max}(r)=\max_{\dim_{\F_{p}}V=r}\ \sum_{v\in V}Z(v).
\end{equation}\end{linenomath}
For $V\le P'$ the same formulas hold for the primed code, except that
the term $-(q-1)$ in \eqref{eq:master} is omitted; in \eqref{eq:drdesc}
the maximum is over $P'$ and $1\le r\le e(m+2)$.
\end{theorem}

\begin{proof}
For $\gamma\in\F_q^*$, the map $\lambda\mapsto
\Tr_{q/p}(\lambda\gamma)$ is a nonzero $\F_p$-linear functional on
$\F_q$. Its kernel has size $p^{e-1}$, so among $\lambda\in\F_q^*$ it
takes nonzero values exactly $q-p^{e-1}=(p-1)p^{e-1}$ times.
The zero symbol contributes zero weight. In particular, $\Psi_1$ is
injective. Let $D$ be the descended image of $V$; by injectivity of the
message parametrization, $\dim_{\F_p}D=r$.
Writing $s(V)=|\Supp(D)|$, we obtain from \eqref{eq:supportcount}
\[
\begin{aligned}
s(V)&=\frac{(p-1)p^{e-1}}{(p-1)p^{r-1}}
       \sum_{v\in V}(q^m-Z(v))\\
    &=q^{m+1}-\frac{q}{p^r}\sum_{v\in V}Z(v).
\end{aligned}
\]
Here the parent word has weight $q^m-Z(v)$ for either code: in the
unprimed case $x=0$ is always a zero and its omission changes neither
the weight nor the difference $q^m-Z(v)$.
The unprimed descended code has length $(q^m-1)(q-1)$, hence
\[
\begin{aligned}
N(V)&=(q^m-1)(q-1)-s(V)\\
&=\frac{q}{p^r}\sum_{v\in V}Z(v)-q^m-(q-1),
\end{aligned}
\]
which proves \eqref{eq:master}. For the primed code, the length is
$q^m(q-1)$, giving $N(V)=\frac{q}{p^r}\sum_{v\in V}Z(v)-q^m$.
Finally, minimizing $s(V)$ over all $r$-dimensional message subspaces
is equivalent to maximizing $\sum_{v\in V}Z(v)$, yielding \eqref{eq:drdesc}
for both codes.
\end{proof}

Equip $P'$ with the symmetric $\F_q$-bilinear pairing
\[
\langle(a,b,c),(u,y,z)\rangle_q=au-\Tr_{q^m/q}(by)+cz,
\]
and use its restriction to $P$ (omitting the last coordinates).
Both pairings are nondegenerate: if $v$ pairs to zero with every vector, testing the scalar coordinates forces its scalar coefficients to vanish, and trace duality then forces its $b$-coordinate to vanish.
In $P$, set $w(x)=(Q(x),x)$; in $P'$, set $w(x)=(Q(x),x,1)$ (the minus sign is incorporated in the pairing). In either space $g_v(x)=\langle v,w(x)\rangle_q$, so exchanging the order of summation gives
\begin{linenomath}\begin{equation}\label{eq:Sigma}
\Sigma_{\max}(r)=\max_{\dim_{\F_{p}}V=r}\ \sum_{x\in\F_{q^{m}}}
p^{\dim_{\F_{p}}(V\cap w(x)^{\perp_q})},
\end{equation}\end{linenomath}
where $w(x)^{\perp_q}$ is the $\F_q$-annihilator
$\{v:g_v(x)=0\}$, not the absolute-trace annihilator of the single
vector $w(x)$. For the unprimed code the summand at $x=0$ is always $p^r$.
The maximum is over subspaces of the corresponding message space.

\begin{theorem}[Scaling of the descended weight hierarchy {\cite[Theorem~4.2 of the revised manuscript]{LSS}}]\label{thm:Ngen}
Let $q=p^e$ and let $N\mid p-1$ satisfy
$\gcd\bigl(N,\frac{q-1}{p-1}\bigr)=1$.
Let $\mathcal C\le\F_q^n$ be an arbitrary $\F_p$-linear code
(in particular, an $\F_q$-linear code), and write $\Psi_N(\mathcal C)$
for its componentwise trace descent as defined in Section~\ref{subsec:descdef}.
Then $\Psi_N$ is injective on $\mathcal C$, and $\Psi_1(\mathcal C)$
is monomially equivalent over $\F_p$ to the $N$-fold repetition of
$\Psi_N(\mathcal C)$. In particular, for every
$1\le r\le\dim_{\F_p}\mathcal C$,
\[
 d_r(\Psi_N(\mathcal C))=\frac1N d_r(\Psi_1(\mathcal C)).
\]
Consequently, in the respective dimension ranges,
\[
 d_r(\mathcal C_{Q,N})=\frac1N d_r(\mathcal C_{Q,1}),\qquad
 d_r(\mathcal C'_{Q,N})=\frac1N d_r(\mathcal C'_{Q,1}).
\]
\end{theorem}

In particular, it suffices to evaluate the hierarchies at $N=1$:
no distribution of the parent symbols among the $N$ cosets is needed.

\begin{lemma}[A disjoint totally singular subspace]\label{lem:disjoint-singular}
Let $(U,Q)$ be a nonsingular quadratic space of dimension $2h$ over $\F_q$,
$h\ge1$, with $\varepsilon_Q=-1$ (the nonsplit case) and polar form
$F_Q(u,v)=Q(u+v)-Q(u)-Q(v)$. Let $B$ be an $\F_p$-subspace of $U$ such
that $|B|\le(q-1)q^h$. Then there is a totally singular $\F_q$-subspace
$S$ of dimension $h-1$ with $B\cap S=\{0\}$.
\end{lemma}
\begin{proof}
For $h=1$, take $S=\{0\}$. Suppose $h\ge2$. Let $T_0=B^{\perp_p}$
be the annihilator of $B$ under $\Tr_{q/p}\circ F_Q$, which is
nondegenerate by the trace-composition argument in Section~\ref{subsec:not}.
Then $T_0^{\perp_p}=B$ and $|B||T_0|=q^{2h}$.
For an $\F_p$-subspace $D$ of $U$, put $Z_D=|\{u\in D:Q(u)=0\}|$,
and write $\chi(t)=\zeta_p^{\Tr_{q/p}(t)}$. By character orthogonality,
\begin{align*}
Z_B
 &=\frac{|B|}{q}
 +\frac{1}{q|T_0|}\sum_{t\in T_0}\sum_{z\in\F_q^*}
    \sum_{b\in U}\chi(zQ(b)+F_Q(t,b))\\
 &=\frac{|B|}{q}
 -\frac{q^{h-1}}{|T_0|}\sum_{t\in T_0}\sum_{z\in\F_q^*}
       \chi(-Q(t)/z)\\
 &=\frac{|B|}{q}+q^{h-1}-\frac{q^h Z_{T_0}}{|T_0|}.
\end{align*}
In the first equality, the indicator of $B$ is
$|T_0|^{-1}\sum_{t\in T_0}\chi(F_Q(t,b))$. For $z\ne0$,
$zQ(b)+F_Q(t,b)=zQ(b+t/z)-Q(t)/z$.
The second equality follows by translation and the nonsplit character sum
$\sum_{b\in U}\chi(zQ(b))=-q^h$ for $z\ne0$, which follows from
\eqref{eq:level}. The last equality uses
$\sum_{z\ne0}\chi(-Q(t)/z)=q-1$ for $Q(t)=0$ and $-1$ otherwise.
Since $Z_{T_0}\ge1$ and $|B|\le(q-1)q^h$, we obtain $Z_B<q^h$.

Let $\mathcal S$ be the nonempty family of totally singular
$\F_q$-subspaces of dimension $h-1$. By \eqref{eq:level}, there are
$(q^{h-1}-1)(q^h+1)$ nonzero singular vectors in $U$.
For any two nonzero singular vectors $u,v$, the map
$\lambda u\mapsto\lambda v$ is an isometry between the lines they span.
Since $F_Q$ is nondegenerate, Witt's extension theorem
\cite[Theorem~8.3]{EKM2008} extends this isometry to an element of
$O(U,Q)$. Thus the orthogonal group acts transitively on these vectors.
An isometry sending $u$ to $v$ induces a bijection between the members
of $\mathcal S$ containing $u$ and those containing $v$. Hence each
nonzero singular vector lies in the same number $k$ of members of
$\mathcal S$.
Counting incident pairs $(u,S)$ with $S\in\mathcal S$
and $0\ne u\in S$ gives
\[
 |\mathcal S|(q^{h-1}-1)=k(q^{h-1}-1)(q^h+1).
\]
Since $h\ge2$, we have $k=|\mathcal S|/(q^h+1)$.
Counting incident pairs $(u,S)$ with $S\in\mathcal S$ and
$0\ne u\in B\cap S$ in two ways, using the fact that each of the
$Z_B-1$ nonzero singular vectors in $B$ belongs to exactly $k$ members
of $\mathcal S$, we obtain
\[
 \sum_{S\in\mathcal S}(|B\cap S|-1)
 =k(Z_B-1)=\frac{|\mathcal S|(Z_B-1)}{q^h+1}<|\mathcal S|.
\]
Since each summand is a nonnegative integer, at least one
$S\in\mathcal S$ satisfies $B\cap S=\{0\}$.
\end{proof}

\begin{lemma}[Zero counts in disjoint cosets]\label{lem:coset-zeros}
Let $V$ be an $r$-dimensional $\F_p$-space, $a:V\to\F_q$ a surjective $\F_p$-linear map, and $G:V\to\F_q$ a homogeneous quadratic map over $\F_p$ (its $e$ coordinate functions in a fixed $\F_p$-basis of $\F_q$ are homogeneous quadratic polynomials). Suppose $U\le\ker a$ is an $\F_p$-subspace of dimension $u_0$ and
$G|_U$ has only the trivial zero. Then $U$ is contained in an inclusion-maximal subspace $M\le V$ on which $G$ has only the trivial zero. It satisfies
\[
 \dim_{\F_p} M\le2e,\qquad \dim_{\F_p} a(M)\le2e-u_0.
\]
Moreover, the number of $v\in V$ with $a(v)\ne0$ and $G(v)=0$ is at least
\[
 (q-|a(M)|)p^{r-e-\dim_{\F_p} M}.
\]
In particular, if $u_0>e$, this number is at least
$(q-p^{2e-u_0})p^{r-3e}$.
\end{lemma}
\begin{proof}
Choose $M\supseteq U$ maximal by inclusion among the subspaces on which $G$ has only the trivial zero.
If $\dim_{\F_p}M>2e$, the sum of the degrees of the nonzero coordinate polynomials of $G|_M$ is at most $2e$. By the Chevalley--Warning theorem \cite[Theorem~6.8]{LN1997}, the number of their common zeros is divisible by $p$, contradicting uniqueness of the zero. Since $U\le M\cap\ker a$, rank--nullity gives the second bound.

For $v\notin M$, maximality gives a nonzero zero $m+tv$ of $G$ in
$M+\F_pv$, where $m\in M$ and $t\in\F_p^*$ since $G|_M$ has only the
trivial zero. By homogeneity, $G(t^{-1}m+v)=0$, so $v+M$ contains a zero.

A coset $v+M$ is disjoint from $\ker a$ if and only if
$a(v)\notin a(M)$. By surjectivity of $a$, the number of vectors with
$a(v)\notin a(M)$ is $(q-|a(M)|)p^{r-e}$. They form disjoint cosets of
$M$, each of size $p^{\dim_{\F_p}M}$. None is $M$ itself,
so each contains a zero of $G$ with nonzero $a$-image. This gives the first lower bound. If $u_0>e$,
then $|a(M)|\le p^{2e-u_0}<q$ and $\dim_{\F_p}M\le2e$, giving the second.
\end{proof}

\begin{theorem}[descended hierarchies]\label{thm:desc}
Let $N\mid p-1$ with $\gcd\bigl(N,\frac{q-1}{p-1}\bigr)=1$, let $r_{Q}\ge1$
with $(q,r_{Q})\neq(2,1)$, and put
\begin{linenomath}\begin{equation}\label{eq:descAB}
r_\ast=e(m-e_{0}),
\end{equation}\end{linenomath}
where $r_\ast$ is the transition threshold, and $e_{0}$ and $\delta_{Q}$ are as in \eqref{eq:e0} and \eqref{eq:delta}.
For $1\le r\le e(m+1)$ the two descended codes have the same $r$-th
generalized Hamming weight, $d_{r}(\mathcal{C}_{Q,N})=d_{r}(\mathcal{C}_{Q,N}')=D_{r}/N$, where
\begin{linenomath}\begin{equation}\label{eq:descclosed}
D_{r}=\begin{cases}
(q-p^{e-r})(q^{m}-q^{m-1}-\delta_{Q}),& 1\le r\le e,\\[1mm]
(q-1)(q^{m}-p^{em-r}-\delta_{Q}),& e<r\le r_\ast,\\[1mm]
(q-1)(q^{m}-q^{e_0})-\delta_{Q}\bigl(p^{r_\ast+e-r}-1\bigr),& r_\ast<r<r_\ast+e,\\[1mm]
(q-1)(q^{m}-p^{e(m+1)-r}),& r_\ast+e\le r\le e(m+1).
\end{cases}
\end{equation}\end{linenomath}
For $e(m+1)<r\le e(m+2)$ the primed code satisfies
\begin{linenomath}\begin{equation}\label{eq:descclosed2}
N\,d_{r}(\mathcal{C}_{Q,N}')=(q-1)q^{m}-p^{e(m+2)-r}+1.
\end{equation}\end{linenomath}
The second range is empty if $r_\ast=e$ and the intermediate range is empty if $e=1$.
The intermediate formula agrees with the adjacent formulas at $r=r_\ast$ and $r=r_\ast+e$.
In particular $N\,d_{ej}=(q-1)d_{j}$ for $1\le j\le m+1$, $d_{j}$ being taken
in the corresponding parent code $\mathcal{C}_{Q}$ or $\mathcal{C}_{Q}'$.
\end{theorem}

\begin{proof}
By Theorem~\ref{thm:Ngen} it suffices to treat $N=1$.
Write $X=\F_{q^m}$ and restore the $q-1$ identically zero coordinates
at $x=0$ for the unprimed code, giving common length $n^*=(q-1)q^m$.
Write $\pi_a$ for projection onto the first coordinate in either message space. As above, set $c=0$ for unprimed messages when using triple notation. For an $r$-dimensional $\F_p$-message space $V$, put
$\Sigma(V)=\sum_{v\in V}Z(v)$ and let $s(V)$ denote the support size of the
descended subcode corresponding to $V$.
Since $\operatorname{wt}(g_v)=q^m-Z(v)$ for either parent code,
Theorem~\ref{thm:master} and its proof give
\begin{equation}\label{eq:descsum}
\begin{aligned}
s(V)&=\frac{q}{p^r}\sum_{v\in V}\operatorname{wt}(g_v),\\
n^*-s(V)&=\frac{q}{p^r}\Sigma(V)-q^m.
\end{aligned}
\end{equation}
We minimize $s(V)$ separately for the two message spaces, equivalently
maximizing $\Sigma(V)$.

\emph{The first two ranges.} Put $d=q^{m}-q^{m-1}-\delta_Q$.
Theorems~\ref{thm:main} and~\ref{thm:mainprime} give
$\operatorname{wt}(g_{v})\ge d$ for $v\neq0$ in either code.
For a nonzero message $v$ with $\pi_a(v)=0$, a nonconstant affine or linear
function has weight $q^m-q^{m-1}$, and a nonzero constant has weight $q^m$;
hence the bound improves to $d+\delta_Q$.
To attain these two weight bounds simultaneously, first let
$j=m-e_{0}\ge1$, so $r_\ast=ej$. By the attainability part of
Lemma~\ref{lem:red} and Theorem~\ref{thm:main}, there exists a
$j$-dimensional $\F_q$-message subspace $H\le P$ with
$\pi_a(H)=\F_q$ whose corresponding parent subcode has support size
$q^m-q^{e_0}-\delta_Q$ (unchanged when evaluated on $X$).
The embedding of $H$ into $P'$ via $c=0$ preserves both its support
size and its first-coordinate projection.
Applying the $\F_q$-analogue of \eqref{eq:supportcount} to the parent
subcode corresponding to $H$ gives
\[
\sum_{v\in H}\operatorname{wt}(g_v)
=(q-1)q^{j-1}(q^m-q^{e_0}-\delta_Q).
\]
Put $K_H=\ker(\pi_a|_H)$, so $|K_H|=q^{j-1}$. Since $j=m-e_0$,
the sum of the individual weight lower bounds is exactly
\[
(q^j-q^{j-1})d+(q^{j-1}-1)(d+\delta_Q)
=(q-1)q^{j-1}(q^m-q^{e_0}-\delta_Q).
\]
Thus every $v\in H\setminus K_H$ has weight $d$, and every nonzero
$v\in K_H$ has weight $d+\delta_Q$.

For any $r$-dimensional $\F_p$-message subspace $V$ in either message space,
put $K_V=\ker(\pi_a|_V)$. By rank--nullity, $|K_V|\ge p^{\max(0,r-e)}$.
Since $\delta_Q>0$, the weight lower bounds give
\[
\begin{aligned}
\sum_{v\in V}\operatorname{wt}(g_v)
&\ge (p^r-|K_V|)d+(|K_V|-1)(d+\delta_Q)\\
&\ge (p^r-1)d+\bigl(p^{\max(0,r-e)}-1\bigr)\delta_Q.
\end{aligned}
\]
To attain this bound for $1\le r\le r_\ast$, choose an $\F_p$-basis
of $H$ whose first $e$ vectors project to a basis of $\F_q$ under
$\pi_a$ and whose remaining vectors form a basis of $K_H$.
Take $V$ spanned over $\F_p$ by the first $r$ basis vectors.
Then $\dim_{\F_p}V=r$ and $\dim_{\F_p}K_V=\max(0,r-e)$;
both inequalities are equalities by the weight properties of $H$,
in either message space (via $c=0$).
Multiplying the resulting minimum by $qp^{-r}$ in
\eqref{eq:descsum} gives the first two lines of \eqref{eq:descclosed}.

For the remaining ranges, use
$\langle v,w\rangle_p=\Tr_{q/p}\langle v,w\rangle_q$ on $P$ or $P'$.
These pairings are nondegenerate by Sections~\ref{subsec:master}
and~\ref{subsec:not}. Write $V^{\perp_p}$ for the corresponding
$\F_p$-annihilator. By Section~\ref{subsec:not}, its $\F_p$-dimension
is $e(m+1)-r$ or $e(m+2)-r$, respectively, and every subspace of that
dimension is the annihilator of an $r$-dimensional message subspace.
The descended coordinate $f_{x,\lambda}(v)=\Tr_{q/p}(\lambda g_v(x))$ equals
$\langle v,\lambda w(x)\rangle_p$ for
$\lambda\in\F_q^*$. Hence the number $n^*-s(V)$ of common zero positions
is the number of pairs $(x,\lambda)\in X\times\F_q^*$ with
$\lambda w(x)\in V^{\perp_p}$. The coordinate-to-column maps are
\[
 (x,\lambda)\longmapsto\lambda w(x)=
 \begin{cases}
 (\lambda Q(x),\lambda x),&\text{unprimed},\\
 (\lambda Q(x),\lambda x,\lambda),&\text{primed}.
 \end{cases}
\]
The multiplicity of a vector is the number of coordinate pairs mapping
to it. In the unprimed case, $u=\lambda Q(x)$ and $y=\lambda x$ give
$Q(y)=\lambda^2Q(x)=\lambda u$. Conversely, for each
$\lambda\in\F_q^*$ satisfying $\lambda u=Q(y)$, the pair
$(\lambda^{-1}y,\lambda)$ is a preimage of $(u,y)$. Since
$x=\lambda^{-1}y$, the multiplicity of $(u,y)$ equals the number of
solutions of $\lambda u=Q(y)$ in $\F_q^*$. Thus $(u,y)$ has
multiplicity $q-1$ if
$u=Q(y)=0$, multiplicity $1$ if $u\ne0$ and $Q(y)\ne0$, and
multiplicity $0$ otherwise. In the primed case, the only possible
preimage of $(u,y,z)$ is $(z^{-1}y,z)$ when $z\ne0$; it exists
precisely when $Q(y)=zu$. Hence its multiplicity is $1$ if $z\ne0$
and $Q(y)=zu$, and $0$ otherwise. In particular, the primed map is
injective.

\emph{The terminal ranges.} Put $J=\ker Q$ and let $w$ be the Witt
index in Proposition~\ref{prop:std}. By Lemma~\ref{lem:e0}, take
\[
 D=J\oplus\langle x_1,\ldots,x_w\rangle_{\F_q},
\]
where $x_j$ is one of the two vectors of the $j$-th hyperbolic pair
in the normal form. Thus $D$ is totally singular of dimension
$e_0=\dim_{\F_q}J+w$, with $D=J$ if $w=0$.
For the unprimed code, let $r_\ast+e\le r\le e(m+1)$ and put
$k=e(m+1)-r$, so $0\le k\le ee_0$.
By the column multiplicities above, $n^*-s(V)\le(q-1)p^k$,
and every $(0,y)\in\{0\}\times D$ has multiplicity $q-1$.
Taking $V^{\perp_p}$ to be any $k$-dimensional $\F_p$-subspace of
$\{0\}\times D$ attains this bound, including the $q-1$ restored
zero positions.

For the primed code, let $r_\ast+e\le r\le e(m+2)$ and put
$k'=e(m+2)-r$, so $0\le k'\le ee_0+e$.
By injectivity of the column map and nonvanishing of the last coordinate,
rank--nullity for the last-coordinate projection on $V^{\perp_p}$ gives
\[
 n^*-s(V)\le p^{k'}-p^{\max(0,k'-e)}.
\]
For equality, span $V^{\perp_p}$ by the first $k'$ vectors of an
$\F_p$-basis of $\{0\}\times D\times\F_q$, taking the basis vectors of
$\{0\}\times\{0\}\times\F_q$ first. Then the last-coordinate projection
has rank $\min(k',e)$, and every vector with $z\ne0$ has multiplicity $1$.
Thus the bound is attained.
For $k'\ge e$ the maximum is $(q-1)p^{k'-e}$, and for $k'<e$ it is
$p^{k'}-1$. Subtracting the respective maxima from $n^*$ gives
the last line of \eqref{eq:descclosed} and \eqref{eq:descclosed2}.

\emph{The intermediate levels: constructions and the split case.} Suppose
$r=r_\ast+i$ with $0<i<e$. Denote the unprimed and primed column
multiplicities above by $\mu$ and $\mu'$, respectively. Writing
$W=V^{\perp_p}$, the common-zero count and annihilator correspondence
give, for the unprimed code,
\[
 \max_{\substack{V\le_{\F_p}P\\\dim_{\F_p}V=r}}
 (n^*-s(V))=
 \max_{\substack{W\le_{\F_p}P\\\dim_{\F_p}W=e(m+1)-r}}
 \sum_{(u,y)\in W}\mu(u,y).
\]
The primed code has the analogous formula with $P'$, $\mu'$ and
annihilator dimension $e(m+2)-r$. By the multiplicity rules,
$\mu(u,y)=\sum_{z\in\F_q}\mu'(u,y,z)$, so $W\times\F_q$
has dimension $e(m+2)-r$ over $\F_p$ and the same multiplicity sum.
Thus the primed maximum is at least the unprimed maximum.
It suffices to attain the target in the unprimed code and prove the
upper bound in the primed code.

The subspace $\{0\}\times D$ chosen above has $\F_p$-dimension $ee_0$
and multiplicity sum $(q-1)q^{e_0}$. As $e(m+1)-r=ee_0+e-i$,
we extend this subspace by $e-i$ dimensions over $\F_p$. Let
$T\le_{\F_p}\F_q$ have dimension $e-i$, so $|T|=p^{e-i}$. We will
construct such an extension whose $|T|-1$ nonzero cosets of
$\{0\}\times D$ each contribute $\delta_Q$ to the multiplicity sum,
giving the target
\begin{linenomath}\begin{equation}\label{eq:desctarget}
n^{*}-D_{r}=(q-1)q^{e_0}+\delta_{Q}(|T|-1).
\end{equation}\end{linenomath}

In the split case, $w\ge1$. Let $v_0$ be the hyperbolic partner of
$x_1$. Then $Q(v_0)=0$ and
$F(v_0,\cdot)|_D\not\equiv0$. In particular $v_0\notin D$. Take
\[
 V^{\perp_p}=\{0\}\times(D\oplus Tv_0),
\]
of $\F_p$-dimension $ee_0+e-i=e(m+1)-r$. For $x\in D$, $t\in T$,
put $y=x+tv_0$; then $Q(y)=tF(x,v_0)$. For each $t\ne0$, rank--nullity for
$F(\cdot,v_0)|_D$ gives $q^{e_0-1}$ singular vectors in $D+tv_0$,
each of multiplicity $q-1$ at first coordinate zero. Thus the common
zero count is
\[
 (q-1)\bigl(q^{e_0}+(|T|-1)q^{e_0-1}\bigr)
 =(q-1)q^{e_0}+\delta_Q(|T|-1),
\]
since $\delta_Q=(q-1)q^{e_0-1}$. The weight-sum lower bound proved
for the first two ranges holds for all $r>e$ in either message space.
By \eqref{eq:descsum} and $d=q^m-q^{m-1}-\delta_Q$, it gives
\[
\begin{aligned}
 s(V)&\ge qp^{-r}\bigl((p^r-1)d+(p^{r-e}-1)\delta_Q\bigr)\\
 &=(q-1)(q^m-p^{em-r}-\delta_Q).
\end{aligned}
\]
Since $r=r_\ast+i$, we have $p^{em-r}=q^{e_0-1}|T|$. Hence
\[
 n^*-s(V)\le(q-1)(p^{em-r}+\delta_Q)
 =(q-1)q^{e_0}+\delta_Q(|T|-1).
\]
Thus the bound is attained in both codes.

In the nonsplit and odd-rank cases, choose a nonzero vector $v_0$
in the anisotropic summand of the normal form. Then $Q(v_0)\ne0$
and $F(v_0,D)=0$. Take
\[
 V^{\perp_p}=\{\,(t,x+tv_0):t\in T,\ x\in D\,\}.
\]
The displayed parametrization is injective and $\F_p$-linear, giving
dimension $(e-i)+ee_0=e(m+1)-r$. With $u=t$ and $y=x+tv_0$,
we have $Q(y)=t^2Q(v_0)$. By the multiplicity rules, the $q^{e_0}$
vectors with $t=0$ have
multiplicity $q-1$, and the $(|T|-1)q^{e_0}$ vectors with $t\ne0$
have multiplicity $1$. Thus the common zero count is
\[
 (q-1)q^{e_0}+(|T|-1)q^{e_0}
 =(q-1)q^{e_0}+\delta_Q(|T|-1),
\]
since $\delta_Q=q^{e_0}$ in these cases.
Taking the product with $\F_q$ in the last coordinate gives the same
count in the primed code. Thus the target in \eqref{eq:desctarget} is attained
in both codes for nonsplit and odd rank; only the common-zero upper bound
remains to be proved.

\emph{The upper bound for even nonsplit rank.}
In either characteristic, suppose $Q$ has nonsplit even rank $r_Q=2h$.
Then $h=w+1\ge1$, $e_0=m-h-1$,
$\delta_Q=q^{e_0}$, $r=e(h+1)+i$ with $0<i<e$, and $q\ge4$.
By the multiplicity identity for $W\times\F_q$, it suffices to bound
the primed code. For $V\le_{\F_p}P'$ of dimension $r$, we claim that
\begin{equation}\label{eq:descupper}
 \Delta(V):=
 \frac{\sum_{v\in V}\operatorname{wt}(g_v)
       -(p^r-1)d-(p^{r-e}-1)\delta_Q}{\delta_Q}
 \ge q^h(p^i-1).
\end{equation}
Indeed, by \eqref{eq:descsum} and the preceding weight-sum calculation,
\[
 s(V)=(q-1)(q^m-p^{em-r}-\delta_Q)+qp^{-r}\delta_Q\Delta(V).
\]
As $p^{em-r}=\delta_Q p^{-i}$ and $|T|=qp^{-i}$,
\eqref{eq:desctarget} yields
\[
\begin{aligned}
 D_r-s(V)&=\delta_Q(1-p^{-i})-qp^{-r}\delta_Q\Delta(V)\\
 &=qp^{-r}\delta_Q\bigl(q^h(p^i-1)-\Delta(V)\bigr).
\end{aligned}
\]
Thus \eqref{eq:descupper} is equivalent to the required $s(V)\ge D_r$.
Since $\operatorname{wt}(g_0)=0$, we split the sum over the
$p^r-|K_V|$ messages in $V\setminus K_V$ and the $|K_V|-1$
nonzero messages in $K_V$. Subtracting the respective weight
lower bounds $d$ and $d+\delta_Q$ from the summands gives
\[
\begin{aligned}
 \sum_{v\in V}\operatorname{wt}(g_v)
 ={}&(p^r-|K_V|)d+(|K_V|-1)(d+\delta_Q)\\
 &+\sum_{v\in V\setminus K_V}(\operatorname{wt}(g_v)-d)
 +\sum_{v\in K_V\setminus\{0\}}
 (\operatorname{wt}(g_v)-d-\delta_Q).
\end{aligned}
\]
Substituting this identity into the definition of $\Delta(V)$ in
\eqref{eq:descupper} yields
\[
\Delta(V)=|K_V|-p^{r-e}+\delta_Q^{-1}
 \sum_{v\in V\setminus K_V}(\operatorname{wt}(g_v)-d)
 +\delta_Q^{-1}\sum_{v\in K_V\setminus\{0\}}
 (\operatorname{wt}(g_v)-d-\delta_Q).
\]
All three terms are nonnegative by the weight bounds and rank--nullity.
If $\pi_a|_V$ is not surjective, then $|K_V|\ge p^{r-e+1}$, giving
\[
 \Delta(V)\ge |K_V|-p^{r-e}
 \ge(p-1)q^hp^i\ge q^hp^i,
\]
which is stronger than \eqref{eq:descupper}. Assume $\pi_a|_V$ is surjective, so $|K_V|=p^{r-e}$.
Here $J=\ker Q=\rad(Q)$ by \eqref{eq:rank2} and
Proposition~\ref{prop:std}. Write $\ell_b(x)=\Tr_{q^m/q}(bx)$ and let
$\varphi:V\to\operatorname{Hom}_{\F_q}(J,\F_q)$,
$(a,b,c)\mapsto\ell_b|_J$. If this $\F_p$-linear map is nonzero, then
$\dim_{\F_p}\ker\varphi\le r-1$. Hence the number of messages with
$a\ne0$ and $\ell_b|_J\not\equiv0$ is
\[
 |V\setminus(K_V\cup\ker\varphi)|
 \ge p^r-|K_V|-|\ker\varphi|
 \ge p^r-p^{r-e}-p^{r-1}.
\]
For each such message, $g_v(x)=0$ is equivalent to
$Q(x)-a^{-1}\ell_b(x)=-a^{-1}c$. Since $Q|_J=0$ and
$-a^{-1}\ell_b|_J$ is a nonzero $\F_q$-linear functional, it is
surjective onto $\F_q$. Thus $Z=\{0\}$ in Lemma~\ref{lem:fib},
applied with $S=X$ and level $-a^{-1}c$; part~(i) gives precisely
$q^{m-1}$ zeros. Consequently each such message has weight
$q^m-q^{m-1}=d+\delta_Q$ and contributes $1$ to the second term
of $\Delta(V)$. Since $q\ge4$ and $p\ge2$,
\[
 \Delta(V)\ge p^r(1-1/q-1/p)\ge p^r/q=q^hp^i.
\]
We may thus assume that all $\ell_b$ vanish on $J$.

Since $J=\ker Q=\rad(Q)$, the forms
$\overline Q(x+J)=Q(x)$ and $\overline F(x+J,y+J)=F(x,y)$
are well defined on $X/J$, and $\overline F$ is nondegenerate.
By trace duality, $b\mapsto\ell_b$ identifies $J^{\perp_{\Tr}}$
with $(X/J)^*$, where $\ell_b$ is viewed as a functional on $X/J$.
The nondegenerate pairing $\overline F$ also identifies $X/J$ with
$(X/J)^*$ via $t\mapsto\overline F(t,\cdot)$. Composing these
identifications gives an $\F_q$-linear isomorphism
$J^{\perp_{\Tr}}\to X/J$, $b\mapsto t_b$, with
$\overline F(t_b,\bar x)=\ell_b(x)$ for $\bar x=x+J$.
By the definition of equivalence of quadratic forms in Section~\ref{subsec:quad},
$Q^*(b):=\overline Q(t_b)$ is equivalent to $\overline Q$ and hence has
the same rank $2h$ and nonsplit type; in particular, $Q^*$ is nonsingular.
For $a\ne0$, by \eqref{eq:pol},
\[
 a\overline Q(\bar x-t_b/a)
 =aQ(x)-\ell_b(x)+Q^*(b)/a.
\]
Thus $g_v(x)=0$ is equivalent to
$\overline Q(\bar x-t_b/a)=(Q^*(b)-ac)/a^2$.
Each quotient vector has $|J|=q^{m-2h}$ lifts, so \eqref{eq:level}
with $R=2h$ and $\epsilon_R=-1$ gives
\[
 Z(v)=\begin{cases}
 q^{m-1}-(q-1)\delta_Q,&Q^*(b)=ac,\\
 q^{m-1}+\delta_Q,&Q^*(b)\ne ac,
 \end{cases}
\]
where $\delta_Q=q^{m-h-1}$. Since
$\operatorname{wt}(g_v)=q^m-Z(v)$ and $d=q^m-q^{m-1}-\delta_Q$,
we obtain
\[
 \operatorname{wt}(g_v)=d+q\delta_Q\,\mathbf1_{\{Q^*(b)=ac\}}.
\]
When $a=0$, the nonzero messages with $b\ne0$ have weight $d+\delta_Q$,
while the nonzero pure constants have weight
$d+\delta_Q+q^{m-1}$. Put
\[
 d_0=\dim_{\F_p}\{(0,0,c)\in V\},\qquad G(a,b,c)=Q^*(b)-ac.
\]
Since $|K_V|=p^{r-e}$ and $q^{m-1}/\delta_Q=q^h$, the decomposition of
$\Delta(V)$ gives
\[
 \Delta(V)=q^h(p^{d_0}-1)
 +q\,\#\{v\in V:\pi_a(v)\ne0,\ G(v)=0\}.
\]
If $d_0\ge i$, this gives the required inequality.

Suppose $d_0<i$. Let $B$ be the image of the $b$-projection on $K_V$.
The kernel of this projection consists of the pure constants in $V$,
so rank--nullity gives
\[
 \dim_{\F_p}B=r-e-d_0=eh+i-d_0,\qquad |B|=q^hp^{i-d_0}.
\]
Since $0\le d_0<i<e$ and $p\ge2$, we have
$p^{i-d_0}\le p^{e-1}=q/p\le q-1$, so $|B|\le(q-1)q^h$.
As $B$ is an $\F_p$-subspace of the nonsingular nonsplit
$2h$-dimensional quadratic space $(J^{\perp_{\Tr}},Q^*)$, all hypotheses
of Lemma~\ref{lem:disjoint-singular} hold. Hence there is a totally singular
$\F_q$-subspace $S$ of dimension $h-1$ with $B\cap S=\{0\}$.
By nondegeneracy of the polar form of $Q^*$, $S^{\perp_{Q^*}}$
has codimension $\dim_{\F_q}S=h-1$ over $\F_q$, hence $e(h-1)$ over
$\F_p$. By the subspace dimension formula and $d_0<i$,
\[
 \dim_{\F_p}(B\cap S^{\perp_{Q^*}})
 \ge\dim_{\F_p}B-e(h-1)=e+i-d_0>e.
\]
By Lemma~\ref{lem:e0}, $S$ is maximal totally singular, so every singular
vector in $S^{\perp_{Q^*}}$ belongs to $S$ (otherwise it extends $S$).
Thus $Q^*$ has only the trivial zero on $B\cap S^{\perp_{Q^*}}$.
Choose a subspace of $B\cap S^{\perp_{Q^*}}$ of $\F_p$-dimension
$e+i-d_0$ and lift it by an $\F_p$-linear section of $K_V\to B$
to $U\le K_V$. Thus $\dim_{\F_p}U=e+i-d_0>e$ and $G|_U$ has only
the trivial zero, since $G(0,b,c)=Q^*(b)$.

Since $Q^*$ is quadratic over $\F_q$ and multiplication in $\F_q$
is $\F_p$-bilinear, $G$ is homogeneous quadratic over $\F_p$.
Apply the last bound in Lemma~\ref{lem:coset-zeros} to $G$,
the surjection $\pi_a|_V$ and $U\le K_V$, with
$u_0=\dim_{\F_p}U=e+i-d_0>e$. Since $2e-u_0=e-i+d_0$
and $r=e(h+1)+i$, we obtain
\[
\begin{aligned}
 \#\{v\in V:\pi_a(v)\ne0,\ G(v)=0\}
 &\ge(q-p^{2e-u_0})p^{r-3e}\\
 &=(q-p^{e-i+d_0})q^{h-2}p^i
 =q^{h-1}(p^i-p^{d_0}).
\end{aligned}
\]
Substitution into the expression for $\Delta(V)$ gives
\[
 \Delta(V)\ge q^h(p^{d_0}-1)+q\cdot q^{h-1}(p^i-p^{d_0})
 =q^h(p^i-1).
\]
This proves \eqref{eq:descupper}, and hence the intermediate-level upper
bound for both codes.

\emph{Odd rank by extension.}
Replace the odd-rank square term $\beta t^2$ in Proposition~\ref{prop:std}
($\beta=1$ if $p=2$) by $\beta(t+\theta\xi)^{q+1}$, with
$\theta\in\F_{q^2}\setminus\F_q$ and $t,\xi\in\F_q$. The expansion
\[
 (t+\theta\xi)^{q+1}=t^2+(\theta+\theta^q)t\xi+\theta^{q+1}\xi^2
\]
shows that this is a quadratic form over $\F_q$. The norm plane is anisotropic;
by \eqref{eq:pol} its polar form on $\F_{q^2}$ is
$\beta((u+v)^{q+1}-u^{q+1}-v^{q+1})
=\beta(u^qv+uv^q)=\beta\Tr_{q^2/q}(u^qv)$, nondegenerate by trace duality.
Thus the extension has dimension $\widetilde m=m+1$, nonsplit even rank
$r_{\widetilde Q}=r_Q+1$ and $\widetilde Q(y,0)=Q(y)$. Via an
$\F_q$-linear isomorphism $\phi:X\oplus\F_q\to\F_{q^{m+1}}$,
trace duality uniquely represents every linear functional
$\ell_b(y)+s\xi$ ($b\in X$, $s\in\F_q$) as
$\Tr_{q^{m+1}/q}(\widetilde b\phi(y,\xi))$.
Thus the enlarged codes have the same form, and their equation
$a\widetilde Q(y,\xi)-\ell_b(y)-s\xi+c=0$ restricts at $\xi=0$ to
$aQ(y)-\ell_b(y)+c=0$.
By \eqref{eq:e0}, \eqref{eq:delta} and \eqref{eq:descAB}, respectively,
\[
\begin{aligned}
 \widetilde e_0&=\widetilde m-\frac{r_{\widetilde Q}+2}{2}
 =(m+1)-\frac{r_Q+3}{2}=m-\frac{r_Q+1}{2}=e_0,\\
 \widetilde\delta_Q&=q^{\widetilde e_0}=q^{e_0}=\delta_Q,\qquad
 \widetilde r_\ast=e(\widetilde m-\widetilde e_0)=r_\ast+e.
\end{aligned}
\]

Let $W$ be the image of $V^{\perp_p}$ under $(u,y)\mapsto(u,(y,0))$
or $(u,y,z)\mapsto(u,(y,0),z)$, respectively, and set
$\widetilde V=W^{\perp_p}$ in the enlarged message space.
By nondegeneracy, $\widetilde V^{\perp_p}=W$.
Since $\dim_{\F_p}W=\dim_{\F_p}V^{\perp_p}$ and the ambient dimension
increases by $e$, in the two cases we obtain
\[
 \dim_{\F_p}\widetilde V
 =e(m+2)-[e(m+1)-r]=e(m+3)-[e(m+2)-r]=r+e.
\]
By the multiplicity rules, the unprimed multiplicity counts solutions
$\lambda\in\F_q^*$ of $\lambda u=Q(y)$, and the primed multiplicity is
$1$ if $z\ne0$ and $Q(y)=zu$, and $0$ otherwise.
Since $\widetilde Q(y,0)=Q(y)$, multiplicities and hence the common-zero
count are preserved. As $(r+e)-\widetilde r_\ast=i$, the even nonsplit
upper bound \eqref{eq:desctarget} applies unchanged ($e_0$, $\delta_Q$ and
$|T|=p^{e-i}$ are unchanged). Together with the constructions, this proves
the intermediate formula.
Finally, since $r_\ast=e(m-e_0)$, $r=ej$ avoids the open intermediate range.
Using $p^e=q$ in \eqref{eq:descclosed}, $N d_{ej}=(q-1)(q^m-q^{m-j}-\delta_Q)$
for $1\le j\le m-e_0$ (first line for $j=1$, second otherwise),
and $N d_{ej}=(q-1)(q^m-q^{m+1-j})$ for $m-e_0+1\le j\le m+1$
(fourth line). By Theorems~\ref{thm:main} and~\ref{thm:mainprime},
this is $(q-1)d_j$ for either corresponding parent code.

\end{proof}

\medskip\noindent\emph{Excluded linear cases.}
In the two exceptional cases settled at the beginning of Section~\ref{sec:ghw},
the effective message spaces are $X^*$ and $X^*\times\F_q$. In the descended codes
their dimensions are $em$ and $e(m+1)$ over $\F_p$.
For $N=1$, the unprimed (restored) columns $\lambda x$ have multiplicity
$q-1$ at every $y\in X$; the primed columns $(\lambda x,\lambda)$
are distinct with nonzero last coordinate. Applying the same
annihilator argument as in the terminal ranges, and scaling by
Theorem~\ref{thm:Ngen}, gives
\[
N d_r(\mathcal C_{Q,N})=(q-1)(q^m-p^{em-r})\quad(1\le r\le em),
\]
\[
N d_r(\mathcal C'_{Q,N})=(q-1)q^m-
 p^{e(m+1)-r}+p^{\max(0,em-r)}
 \quad(1\le r\le e(m+1)).
\]
Thus the hierarchies agree through $r=em$; the redundant coefficient
$a$ is not included in the effective message dimension.

The following examples illustrate the complete weight hierarchies
given by Theorem~\ref{thm:desc}. The results in each example can also
be verified by direct computation in Magma.

\begin{example}[One intermediate level]\label{ex:desc48}
Let $q=4$, $m=2$, $N=1$, and take $Q(x)=x^5=\mathrm{N}_{16/4}(x)$ on
$\F_{16}$, as in the $q=4$ case of Example~\ref{ex:xom}.
The form is anisotropic, so $r_Q=2$, $\sigma=0$, $\varepsilon_Q=-1$,
$e_0=0$, $\delta_Q=1$ and $r_\ast=4$.
The descended codes have parameters $[45,6,22]_2$ and $[48,8,22]_2$,
respectively, and Theorem~\ref{thm:desc} gives
\[
 (d_r(\mathcal{C}_{Q,1}))_{r=1}^6=(22,33,39,42,44,45),
\]
\[
 (d_r(\mathcal{C}'_{Q,1}))_{r=1}^8=(22,33,39,42,44,45,47,48).
\]
The intermediate level is $D_5=3(16-1)-(2-1)=44$.
The primed code is the binary code of \cite[Example 3]{XOM2023}.
\end{example}

\begin{example}[An odd-rank form in characteristic two]\label{ex:descodd}
Let $q=4$, $m=3$, $N=1$, and take the quadratic form
\[
 Q(x)=\Tr_{64/4}(x^5),\qquad x\in\F_{64}.
\]
Its polar form is $F(x,y)=\Tr_{64/4}(x^4y+xy^4)
=\Tr_{64/4}((x^4+x^{16})y)$, so trace duality gives
$\operatorname{rad}(Q)=\{x\in\F_{64}:x^4+x^{16}=0\}=\F_4$.
For $x\in\F_4$, one has $Q(x)=x^2$, hence $\ker Q=\{0\}$,
$\nu=1$ and $\sigma=1$.
Thus $r_Q=3$, $e_0=1$, $\delta_Q=4$ and $r_\ast=4$.
The descended codes have parameters $[189,8,88]_2$ and $[192,10,88]_2$,
respectively, and Theorem~\ref{thm:desc} gives
\[
 (d_r(\mathcal{C}_{Q,1}))_{r=1}^8=(88,132,156,168,176,180,186,189),
\]
\[
 (d_r(\mathcal{C}'_{Q,1}))_{r=1}^{10}
 =(88,132,156,168,176,180,186,189,191,192).
\]
The intermediate level is $D_5=3(64-4)-4(2-1)=176$.
\end{example}

\begin{example}[Two intermediate levels]\label{ex:desceight}
Let $q=8$, $m=2$, $N=1$, and take $Q(x)=x^9=\mathrm{N}_{64/8}(x)$ on $\F_{64}$. The form is anisotropic, so $r_Q=2$, $\sigma=0$, $\varepsilon_Q=-1$, $e_0=0$, $\delta_Q=1$ and $r_\ast=6$. The descended codes have parameters $[441,9,220]_2$ and $[448,12,220]_2$, respectively, and
\[
 (d_r(\mathcal{C}_{Q,1}))_{r=1}^9=(220,330,385,413,427,434,438,440,441),
\]
\[
 \begin{split}
 (d_r(\mathcal{C}'_{Q,1}))_{r=1}^{12}={}&(220,330,385,413,427,434,\\
 &438,440,441,445,447,448).
 \end{split}
\]
The intermediate levels are $D_7=7(64-1)-(4-1)=438$ and $D_8=7(64-1)-(2-1)=440$. 
\end{example}

\begin{example}[Odd characteristic and nontrivial descent index]\label{ex:desc27}
Let $q=27$, $m=2$, and take $Q(x)=x^{28}=\mathrm{N}_{729/27}(x)$ on $\F_{729}$. The form is anisotropic, so $r_Q=2$, $\sigma=0$, $\varepsilon_Q=-1$, $e_0=0$, $\delta_Q=1$ and $r_\ast=6$. Since $p=3$, $2\mid p-1$, and $\gcd(2,(q-1)/(p-1))=\gcd(2,13)=1$, both $N=1$ and $N=2$ are admissible.
For $N=1$, the descended codes have parameters $[18928,9,12618]_3$ and $[18954,12,12618]_3$, respectively; for $N=2$, they have parameters $[9464,9,6309]_3$ and $[9477,12,6309]_3$, respectively.
By Theorem~\ref{thm:desc}, the primed hierarchies are
\[
\begin{aligned}
(d_r(\mathcal{C}'_{Q,1}))_{r=1}^{12}={}&(12618,16824,18226,18694,18850,18902,\\
 &18920,18926,18928,18946,18952,18954),\\
(d_r(\mathcal{C}'_{Q,2}))_{r=1}^{12}={}&(6309,8412,9113,9347,9425,9451,\\
 &9460,9463,9464,9473,9476,9477).
\end{aligned}
\]
The unprimed hierarchies are the respective first nine entries. The intermediate levels for $N=1$ are $D_7=26(729-1)-(9-1)=18920$ and $D_8=26(729-1)-(3-1)=18926$; for $N=2$, they are halved by Theorem~\ref{thm:Ngen}.
\end{example}

\section{Conclusion}\label{sec:concl}

The principal result, Theorem~\ref{thm:desc}, gives all generalized
weights after prime-field descent. In particular the nonsplit and
odd-rank intermediate levels require a sharp multiset intersection
bound in trace annihilators. Its proof establishes attainability in
both message spaces and treats the two characteristics uniformly.
The parent hierarchy is a necessary input, recovered by
Theorem~\ref{thm:Ms}; its overlapping cases agree with
\cite{HLL2025,LCL2026,CLWZ2026}. The descent index is handled by
Theorem~\ref{thm:Ngen}. Levels divisible by $e$ recover the parent
weights, whereas the new intermediate formulas determine the
hierarchy between these levels.

\section*{Statements and Declarations}

\noindent\textbf{Competing interests.} The author has no competing interests to declare that are relevant to the content of this article.

\noindent\textbf{Funding.} This work was supported by the National Natural Science Foundation of China (Grant No.~12001312).

\noindent\textbf{Data availability.} No external datasets are required. The numerical checks of the examples and selected finite-parameter cases can be reproduced using the accompanying verification programs. 

\end{document}